\documentclass[
  reprint,
  superscriptaddress,
  amsmath,amssymb,
  aps,
  prl,
  longbibliography,
  nobalancelastpage
]{revtex4-2}

\usepackage[utf8]{inputenc}
\usepackage[T1]{fontenc}

\usepackage{dsfont}
\usepackage{mathtools}
\usepackage{bm,bbm,MnSymbol}
\usepackage{physics}

\usepackage{graphicx}
\usepackage{dcolumn}
\usepackage{booktabs}
\usepackage[svgnames]{xcolor}

\usepackage[top=2cm, bottom=2cm, left=1.5cm, right=1.5cm]{geometry}

\usepackage{enumitem}
\usepackage{braket}
\usepackage{cancel}
\usepackage[normalem]{ulem}
\usepackage{tikz}
\usetikzlibrary{matrix,fit,calc,backgrounds}

\usepackage{orcidlink}

\usepackage{hyperref}
\hypersetup{
    colorlinks=true,
    citecolor=blue,
    linkcolor=blue,
    filecolor=blue,
    urlcolor=DarkBlue,
    pdftitle={Berezinskii\textendash Kosterlitz\textendash Thouless Transition in a Non-Interacting Bose Gas},
}
\newcommand{\prlsec}[1]{\textit{#1.—}}

\makeatletter
\def\frontmatter@thefootnote{\altaffilletter@sw{\@alph}{\@fnsymbol}{\numexpr\csname c@\@mpfn\endcsname+1\relax}}
\makeatother

\begin{document}
\title{Berezinskii--Kosterlitz--Thouless Transition in a Non-Interacting Bose Gas}
\author{Harvey~Weinberger\,\orcidlink{0009-0005-3958-9558}}
 \email[Corresponding author: ]{harvey.weinberger.22@ucl.ac.uk}
 \affiliation{Department of Physics and Astronomy, \href{https://ror.org/02jx3x895}{University College London}, Gower Street, WC1E 6BT London, United Kingdom}
\author{Wojciech~Bukalski\,\orcidlink{0009-0005-9515-5906}}
 \affiliation{Department of Physics and Astronomy, \href{https://ror.org/02jx3x895}{University College London}, Gower Street, WC1E 6BT London, United Kingdom}
\author{Marzena~H.~Szyma\'nska\,\orcidlink{0000-0002-2785-7157}}
 \affiliation{Department of Physics and Astronomy, \href{https://ror.org/02jx3x895}{University College London}, Gower Street, WC1E 6BT London, United Kingdom}
\date{\today}

\begin{abstract}
We show that a non-interacting but dissipative photon gas, driven by a molecular dye reservoir, exhibits a Berezinskii--Kosterlitz--Thouless (BKT) transition. This transition occurs in the absence of Hamiltonian photon--photon interactions, which are required for BKT in a closed system. The molecular--photon detuning mediates a crossover from near-equilibrium behaviour at weaker red detuning to a strongly non-equilibrium regime at large detuning. We establish these results numerically and interpret them using the low-energy theory for the \(\mathrm{U}(1)\) phase mode, evolving according to a stable Kuramoto--Sivashinsky equation, predicted to flow to the Kardar--Parisi--Zhang universality class, but beyond current experimental length scales. We reveal a hierarchy of regimes, placing the photon--dye system between equilibrium Bose gases and driven-dissipative systems far from equilibrium.
\end{abstract}

\maketitle

In two-dimensional systems with local interactions, the Hohenberg--Mermin--Wagner theorem prohibits finite-temperature spontaneous breaking of continuous symmetries, and hence true off-diagonal long-range order~\cite{PhysRev.158.383,PhysRevLett.17.1133,Pitaevskii2016}. Nevertheless, bosonic systems with a global \(\mathrm{U}(1)\) symmetry can undergo a Berezinskii--Kosterlitz--Thouless (BKT) transition, where vortex--antivortex binding permits quasi-long-range order (QLRO)~\cite{Pitaevskii2016,berezinskii1971destruction,J_M_Kosterlitz_1973,PhysRevLett.87.270402}. In equilibrium Bose gases, repulsive Hamiltonian interactions suppress density fluctuations and establish a finite healing length that sets the vortex core size. Above this length scale, phase dynamics controls long-distance coherence. The BKT transition does not smoothly connect to its non-interacting limit. The critical phase-space density diverges logarithmically as interactions vanish~\cite{PhysRevLett.87.270402}. In this limit, the system reduces to an ideal Bose gas with exponentially decaying correlations~\cite{PhysRevLett.87.270402,Hadzibabic2011}. However, dissipation can mediate effective interactions, stabilising vortex binding~\cite{PhysRevA.104.043516,PhysRevLett.125.215301}. It remains unclear which equilibrium BKT features persist under purely dissipative nonlinearity, and how they manifest in the spatiotemporal coherence of large but finite systems.

Dye-filled microcavities provide a natural platform for addressing how the absence of interactions affects vortex binding. Photon--photon interactions are negligible, only arising from higher-order Kerr or delayed thermo-optical effects~\cite{Klaers2010,PhysRevA.89.033844}. Repeated absorption and emission by dye molecules thermalise the photons with the surrounding solution. Unlike cold atoms, the photon gas is inherently open, and its steady state is determined by the interplay between drive, dissipation, and dye-mediated thermalisation~\cite{Klaers2010,Kirton_2013, PhysRevLett.112.030401, PhysRevLett.126.150602}. Of particular interest here are spatially extended gases in flat or box-like potentials~\cite{doi:10.1126/science.abm2543}, where BKT ordering can be directly probed. 

We investigate the general question of ordering in a driven-dissipative but non-interacting Bose gas, using the example of two-dimensional photons and developing a phase-space formulation of the quantum photon--dye model~\cite{PhysRevA.93.013829}. Assuming rapid molecular decoherence, we truncate the evolution to a drift-diffusion process, which is controlled in the large classical reservoir limit. The resulting equations describe a photon field coupled to a classical reservoir with mode-dependent absorption and emission whose rates satisfy the Kennard--Stepanov (KS) relation~\cite{PhysRevLett.125.215301,PhysRevA.104.043516}. Compared to the phenomenological field models in Refs.~\cite{PhysRevA.101.043814,PhysRevLett.125.215301,PhysRevA.104.043516}, we include molecular decay into non-cavity modes, and retain the full mode-dependent absorption and emission rates from experimental Rhodamine 6G data~\cite{Schmitt2024Rhodamine6G}. With increasing molecular drive, we find a transition from a vortex-rich regime with exponentially decaying correlations to a QLRO regime with algebraic correlations. Close to the zero-phonon line (ZPL), the transition resembles equilibrium BKT. There, the algebraic decay of phase correlations agrees with the equilibrium prediction from the superfluid density, while the longitudinal-sum rule, linking the longitudinal current response to the physical total density, holds more accurately. At large red detuning, the transition departs from equilibrium BKT behaviour.

\begin{figure}[ht] 
\centering \includegraphics[width=\linewidth,trim=0 11.5bp 0 0,clip]{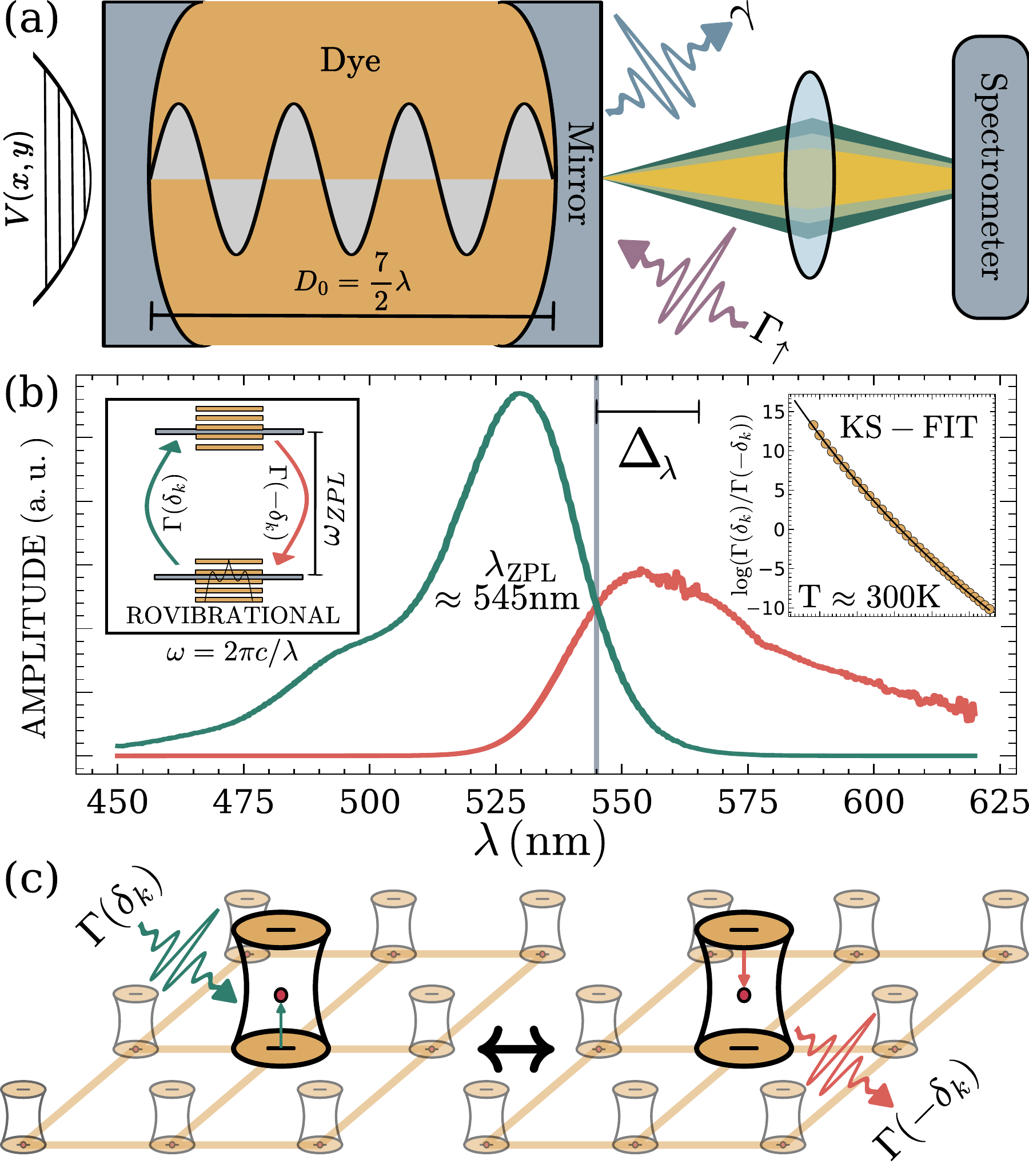} 
\caption{ {\bf{Dye-filled microcavity setup.}} (a) Experimental setup showing photon confinement between Bragg mirrors. (b) Molecular absorption \(\Gamma(\delta_{\mathbf{k}})\) (green) and emission \(\Gamma(-\delta_{\mathbf{k}})\) (red), with detuning \(\delta_{\mathbf{k}}=\omega_{\mathbf{k}}-\omega_{\mathrm{ZPL}}\) from Rhodamine 6G spectral data~\cite{Schmitt2024Rhodamine6G}. Inset shows the KS fit, giving \(T\approx300\,\mathrm{K}\). (c) Incoherent photon--dye exchange scatters photons between modes without direct photon--photon interactions.}\label{fig:photoncavitysetup}
\end{figure}

Nevertheless, the photon gas is an open system that is only approximately in thermal equilibrium. In polariton systems, interactions provide the phase stiffness, and the phase scaling directly crosses over from Gaussian Edwards--Wilkinson (EW) to Kardar--Parisi--Zhang (KPZ) universality~\cite{PhysRevX.5.011017,Fontaine_2022,widmann2025observationkardarparisizhanguniversalscaling}. Without interactions, the photon gas instead shows a hierarchy of scaling regimes. At short wavelengths, the dye thermalises each mode through the KS relation, and the phase satisfies an emergent fluctuation--dissipation relation supporting algebraic order and a finite superfluid fraction. The detuning sets the momentum of a crossover to an intermediate non-thermal regime governed by hyperviscous \(k^{4}\) relaxation, which underlies the departure from equilibrium BKT at large red detuning. At this scale, density and molecular fluctuations can be integrated out and the low-energy phase theory follows a noisy Kuramoto--Sivashinsky equation (nKSE) in its stable regime. Asymptotically, the nKSE is expected to flow to the KPZ universality class~\cite{PhysRevE.52.4853,PhysRevB.94.104520,PhysRevX.5.011017, widmann2025observationkardarparisizhanguniversalscaling}. Our results establish a dissipation-supported BKT transition and a finite superfluid fraction in a two-dimensional photon gas with no Hamiltonian interactions, while identifying the scales at which non-thermal behaviour and eventually KPZ universality may emerge.

\prlsec{Photon--Molecular Dye Model} We start from a microscopic model of the relevant processes, to describe the experiment closely. In Fig.~\ref{fig:photoncavitysetup}(a), rovibrationally dressed dye molecules act as a thermalised reservoir for cavity photons through mode-dependent photon absorption \(\Gamma(\delta_{\mathbf{k}})\) and emission \(\Gamma(-\delta_{\mathbf{k}})\)~\cite{Kirton_2013,PhysRevA.91.033826}. For paraxial cavity photons, the detuning of Fourier mode \(\mathbf{k}\) from the molecular ZPL is given by \(\delta_{\mathbf{k}} = \Delta+K_m k^2\) where \(\Delta =\omega_c-\omega_{\mathrm{ZPL}}\), and \(K_{m}=1/(2m_{\mathrm{ph}})\) is set by the effective photon mass. Thermalisation of the dye molecules results in the KS relation, \(\Gamma(\delta_{\mathbf{k}}) = e^{\beta \delta_{\mathbf{k}}} \Gamma(-\delta_{\mathbf{k}})\), where \(\beta=(k_{B}T)^{-1}\). Following a polaron transformation and Born--Markov elimination of the rovibrational degrees of freedom~\cite{Kirton_2013}, the combined photon--molecular dynamics is encoded in a non-secular Redfield-like equation~\cite{PhysRevA.93.013829}. Motivated by this, our starting point is the following completely positive Lindblad form~\cite{Davidovi__2020},
\begin{equation}
\begin{aligned}
\partial_t\hat\rho={}&-i[\hat H_0,\hat\rho]+\frac{\gamma}{2}\sum_{\mathbf k}\mathcal L[\hat a_{\mathbf k},\hat\rho]+\frac12\sum_i\Big\{\Gamma_{\uparrow}\mathcal L[\hat\sigma_i^+,\hat\rho]\\
&+\Gamma_{\downarrow}\mathcal L[\hat\sigma_i^-,\hat\rho]+\mathcal L\big[\hat A(\mathbf r_i)\hat\sigma_i^+,\hat\rho\big]+\mathcal L\big[\hat E^\dagger(\mathbf r_i)\hat\sigma_i^-,\hat\rho\big]\Big\},
\end{aligned}
\label{eq:master}
\end{equation}
where \(\mathcal L[\hat X,\hat\rho]=2\hat X\hat\rho\hat X^\dagger-\{\hat X^\dagger\hat X,\hat\rho\}\), and the non-interacting Hamiltonian is \(\hat H_0=\sum_{\mathbf k}\delta_{\mathbf k}\hat a^\dagger_{\mathbf k}\hat a_{\mathbf k}\). The operators \(\hat\sigma_i^\pm\) raise and lower dye molecule \(i\) at \(\mathbf r_i\). Molecules locally absorb from and emit into the filtered fields \(\hat A(\mathbf r)=\sum_{\mathbf k}u_{\mathbf k}(\mathbf r)\sqrt{\Gamma(\delta_{\mathbf k})}\,\hat a_{\mathbf k}\) and \(\hat E(\mathbf r)=\sum_{\mathbf k}u_{\mathbf k}(\mathbf r)\sqrt{\Gamma(-\delta_{\mathbf k})}\,\hat a_{\mathbf k}\). Molecules are pumped at rate \(\Gamma_{\uparrow}\) and decay into non-cavity modes at rate \(\Gamma_{\downarrow}\), while cavity photons are lost at rate \(\gamma\). For the BKT transition, we consider an extended geometry with plane wave eigenmodes \(u_{\mathbf k}(\mathbf r)=e^{i\mathbf k\cdot\mathbf r}/\sqrt{A}\) for system area \(A\). The molecules dephase rapidly through dye--solvent collisions~\cite{PhysRevA.93.013829}, allowing intermolecular coherences to be neglected. In this vein, we restrict the state to the semiclassical manifold
\begin{equation}
\hat\rho(t)=\sum_C\hat\rho_C(t)\otimes|C\rangle\langle C|,\qquad\mathrm{Tr}\,\hat\rho_C=P(C),
\label{eq:ansatz}
\end{equation}
where \(C=(c_1,\ldots,c_{N_M})\in \{0,1\}^{N_M}\) specifies the configuration of each of the \(N_M\) molecules, and \(\hat\rho_C\) is the photon state conditioned on it. Substituting Eq.~\eqref{eq:ansatz} into Eq.~\eqref{eq:master} gives rise to coupled equations for the conditioned photon state \(\hat{\rho}_C(t)\). Under the dynamics, the diagonality of molecular correlations is preserved. 

We divide the molecules of uniform density \(M\) into lattice cells \(j\) of area \(d_A\), each containing \(N_c = M d_A\) molecules, coupled to a photon field \(\hat{\psi}(\mathbf{x}_{j}) = \sum_{\mathbf k} u_{\mathbf{k}}(\mathbf{x}_j) \hat{a}_{\mathbf{k}}\). Assuming equal photon--molecular couplings within each cell, the molecular configurations are grouped by their cell excitation number \(M_j\). Each coarse-grained molecular configuration is specified by \(\mathbf M=(M_1,\ldots,M_{N_s})\), where \(N_s\) is the number of spatial cells, and the conditioned density matrix reads \(\hat{\rho}(\mathbf{M})\). We map the operator equations to their Wigner--Weyl representation, generating at most second-order derivatives in phase-space variables \((\alpha_\mathbf{k}, \alpha_\mathbf{k}^{*})\). Approximating the excitation fraction per cell \(f_{j}=M_j /N_c \in [0,1]\) as continuous, we perform a Kramers--Moyal expansion for the molecular transitions in orders of \(1/N_c\). Truncating at second order gives a diffusion process for the photon modes \(\alpha_\mathbf{k}\), coupled to the molecular occupations \(f_{j}\),
\begin{equation}
\begin{aligned}
d\alpha_{\mathbf k}={}&\Big\{-\big(i\delta_{\mathbf k}+\tfrac{\gamma}{2}\big)\alpha_{\mathbf k}\\&-\tfrac{N_c}{2}\textstyle\sum_j\big[(1-f_j)c^*_{j\mathbf k}A_j-f_je^*_{j\mathbf k}E_j\big]\Big\}dt+d\xi_{\mathbf k},\\
df_j={}&\Big\{(1-f_j)\big(\Gamma_{\uparrow}+|A_j|^2-\tfrac12\bar\Gamma^{\mathrm a}\big)\\&-f_j\big(\Gamma_{\downarrow} + |E_j|^2+\tfrac12\bar\Gamma^{\mathrm e}\big)\Big\}dt+d\eta_j,
\end{aligned}
\label{eq:fulldyeequations}
\end{equation}
with mode-dependent absorption and emission amplitudes \(c_{j\mathbf k}=u_{\mathbf k}(\mathbf x_j)\sqrt{\Gamma(\delta_{\mathbf k})}\) and \(e_{j\mathbf k}=u_{\mathbf k}(\mathbf x_j)\sqrt{\Gamma(-\delta_{\mathbf k})}\), and spectrally filtered fields \(A_j=\sum_{\mathbf k}c_{j\mathbf k}\alpha_{\mathbf k}\) and \(E_j=\sum_{\mathbf k}e_{j\mathbf k}\alpha_{\mathbf k}\). The additional terms \(\bar\Gamma^{\mathrm a,e}=A^{-1}\sum_{\mathbf k}\Gamma(\pm\delta_{\mathbf k})\) arise from symmetric ordering corrections. The It\^o noises describe fluctuations due to incoherent coupling and dissipation channels. Their correlations are specified in the Supplemental Material~\cite{SupplementalMaterial}. The real-space photon field is constructed as \(\psi(\mathbf{x}_{j})=\sum_{\mathbf k}u_{\mathbf k}(\mathbf x_j)\alpha_{\mathbf k}\), while the physical density is \(\rho\equiv\langle\hat\psi^\dagger\hat\psi\rangle=\langle|\psi|^2\rangle- (2d_A)^{-1}\)~\footnote{In our simulations, we employ a mode cutoff to ensure positivity of the diffusion matrix at large red detunings such that the physical density reads \(\rho=\langle|\psi|^2\rangle- N_p/(2A)\), with \(N_p\) the number of modes retained below the cutoff.}. This construction allows us to retain the full Rhodamine 6G spectra shown in Fig.~\ref{fig:photoncavitysetup}(b)~\cite{Schmitt2024Rhodamine6G} up to a cutoff, including their contribution to fluctuations. For each detuning, we vary the shape of the emission spectrum while holding its value at the cavity frequency, \(\Gamma(-\Delta)\), fixed. In the Supplemental Material~\cite{SupplementalMaterial}, we compare with the linear treatment of the rates, which recovers the equations introduced in Refs.~\cite{PhysRevLett.125.215301,PhysRevA.104.043516}. Molecular and photonic fluctuations are correlated since incoherent exchange preserves the total excitation number \(\mathcal{N} = N_{\mathrm{ph}} +N_c\sum_jf_j\), where \(N_{\mathrm{ph}}=\sum_{\mathbf k}(|\alpha_{\mathbf k}|^2-\tfrac12)\) is the photon number. This manifests in the steady-state excitation number being determined by the balance between pumping, molecular decay and cavity loss.  

\begin{figure}[ht]
  \centering
  \includegraphics[width=\linewidth]{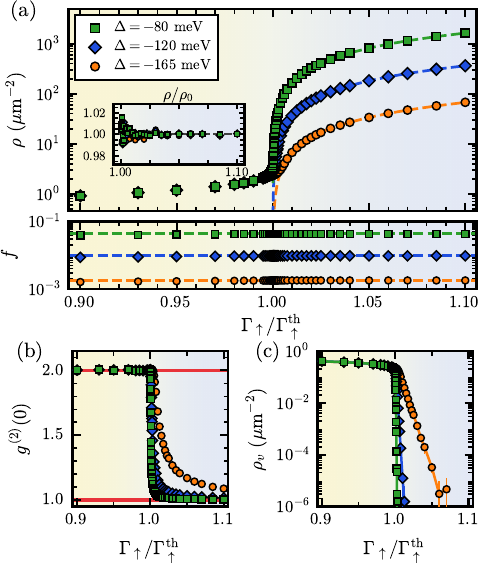}
  \caption{{\bf Crossover from disordered to ordered phase.} (a) Steady-state photon density \(\rho\) and excited-molecule fraction \(f\), for three detunings. Mean-field predictions, \(\rho_0\) and \(f_0\), are denoted by dashed lines, and the inset shows \(\rho/\rho_0\). (b) Equal-time second-order coherence \(g^{(2)}(0)\), indicating a transition from chaotic to Poissonian statistics. (c) Steady-state vortex density, \(\rho_{v}\), showing the suppression of topological defects with increasing pump. }\label{fig:dualaxis-nss-mess-rp}
\end{figure}

The photonic--molecular system exhibits an ordering transition at a critical pump, as detailed in Fig.~\ref{fig:dualaxis-nss-mess-rp}. Across the transition, photon statistics shift from chaotic, with \(g^{(2)}(0) \simeq 2\), towards Poissonian, with \(g^{(2)}(0)\simeq 1\), indicating a suppression of density fluctuations, alongside vortex suppression. To locate the mean-field gain threshold, we consider the uniform zero-momentum sector. Since \(\delta_{\mathbf{k}=\mathbf{0}}= \Delta \), the net photon gain at the cavity frequency reads \(G(f)=M[\Gamma^{\mathrm e}_{\omega_c}f-\Gamma^{\mathrm a}_{\omega_c}(1-f)]-\gamma\), with rates \(\Gamma^{\mathrm a}_{\omega_c}=\Gamma(\Delta)=e^{\beta\Delta}\Gamma^{\mathrm e}_{\omega_c}\) and \(\Gamma^{\mathrm e}_{\omega_c}=\Gamma(-\Delta)\). The stationary molecular excitation fraction is fixed by \(G(f)=0\), giving
\begin{equation}
\begin{aligned}
    f_{0} &= \dfrac{\Gamma^{\mathrm a}_{\omega_c} + \gamma/M}{\Gamma^{\mathrm e}_{\omega_c} + \Gamma^{\mathrm a}_{\omega_c}}\approx \dfrac{1}{1+e^{-\beta \Delta}} \, , 
\end{aligned}
\label{eq:f0}
\end{equation}
where the approximation follows from the KS relation and weak cavity loss, \(\gamma / (M \Gamma^{\mathrm a}_{\omega_c}) \ll 1\). This measures the competition between cavity loss and molecular absorption, with larger values favouring photon escape before reabsorption and hence more laser-like behaviour~\cite{PhysRevA.93.013829}. The gain balance gives the mean-field density \(\rho_0=M[\Gamma_{\uparrow}(1-f_0)-\Gamma_{\downarrow}f_0]/\gamma\), with threshold \(\Gamma_{\uparrow}^{\mathrm{th}}=\Gamma_{\downarrow}f_0/(1-f_0)\simeq\Gamma_{\downarrow}e^{\beta\Delta}\)~\cite{PhysRevA.93.013829}. As the cavity resonance approaches the ZPL, absorption increases, giving rise to a larger effective molecular reservoir and increased thermalisation~\cite{PhysRevA.91.033826}. 

\begin{figure*}[t]
    \centering
    \includegraphics[width=\textwidth]{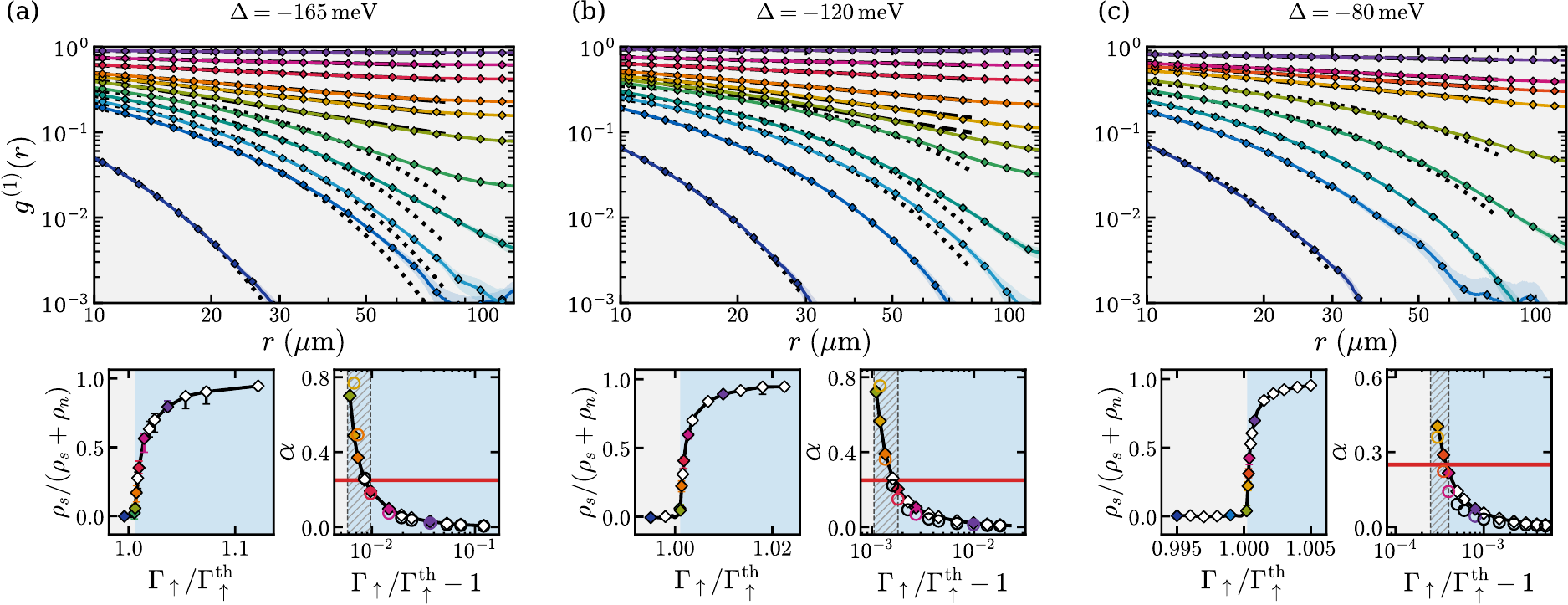}
    \caption{{\bf Spatial coherence across the ordering transition.} Top row: \(g^{(1)}(r)\) with exponential (dotted) and algebraic (dashed) fits for different \(\Gamma_{\uparrow}\) shown by different colours. Lower left: the superfluid fraction \(\rho_s/(\rho_s+\rho_n)\) from the current--current correlator. Lower right: the algebraic exponents \(\alpha\) (diamonds, colours from the top row, white otherwise) from fits of \(g^{(1)}(r)\), compared to \(\alpha_T=k_BT/(4\pi K_m\rho_s)\), using \(T\) from Fig.~\ref{fig:temperature_r6g} (circles). For error bars see the Supplemental Material~\cite{SupplementalMaterial}. The transition region is denoted by the hatching, from the BIC crossover to the first \(\Gamma_{\uparrow}\) with \(\alpha<1/4\). The red line denotes \(\alpha_c=1/4\).}
\label{fig:g1_r}
\end{figure*}

\prlsec{Berezinskii--Kosterlitz--Thouless Transition}
The transition is characterised by the first-order correlator
\begin{equation}
    g^{(1)}(\mathbf{r},\Delta t=0) = \dfrac{\overline{\left\langle \hat\psi^{\dagger}(\mathbf{x}_{0}+\mathbf{r},t_{0})\hat\psi(\mathbf{x}_{0},t_{0})\right\rangle}}{\sqrt{\overline{\rho(\mathbf{x}_{0}+\mathbf{r},t_{0} )}\,\overline{\rho(\mathbf{x}_{0},t_{0})}}}.
\end{equation}
The expectation values are evaluated by averaging over independent realisations of the Wigner ensemble, while \(\overline{\;\,\cdot\,\;}\) signifies additional averaging over the reference points. We examine the BKT transition by looking at the equal-time spatial correlations, presented in Fig.~\ref{fig:g1_r} for system size \(L=256\,\mu\mathrm{m}\). Increasing molecular drive \(\Gamma_{\uparrow}\) leads to a crossover from exponential to algebraic decay, with \(g^{(1)}(\mathbf{r},0)\sim |\mathbf{r}|^{-\alpha}\). We compare both power-law and exponential fits in an intermediate window to avoid both ultraviolet effects at small distances and finite-size effects from periodic boundary conditions at long distances. This is assessed using the Bayesian information criterion (BIC)~\cite{Schwarz1978,Sethna_2022,comaron2020BKT}. The regime in which power law fits better is shown by the blue shading in the lower panels. This indicates that even in the absence of Hamiltonian interactions, the system generates algebraic correlations. Unlike equilibrium BKT, the algebraic exponent in driven systems is not bounded by the critical value \(\alpha_c=1/4\)~\cite{PhysRevX.5.041028}. For stronger red detuning, \(\Delta=-165\, \mathrm{meV}\), the transition resembles a smooth crossover with algebraic exponents as large as \(\alpha \approx 0.7\). By contrast, for detuning \(\Delta = -80 \, \mathrm{meV}\), the transition is more consistent with equilibrium BKT, with \(\alpha\approx 0.4\) at the transition. To ascertain whether photon gases exhibit superfluidity, we examine the static quantum current--current correlator. This treatment is valid when the photon gas is well described by an effective Gibbs measure at temperature \(T_{\mathrm{eff}}\). The current--current correlator decomposes into longitudinal and transverse components,
\begin{equation}
\frac{\langle\hat{\mathbf{J}}_{i}(\mathbf{k})\hat{\mathbf{J}}_{j}(-\mathbf{k})\rangle}{A}=\frac{k_{i}k_{j}}{k^{2}}C_{L}(k)+\left(\delta_{ij}-\frac{k_{i}k_{j}}{k^{2}}\right)C_{T}(k).
\label{eq:current_correlator}
\end{equation}
Their long-wavelength limits \(k \rightarrow 0\) give the total and normal densities, \(C_L\to(\rho_s + \rho_n) m_{\mathrm{ph}} k_BT\) and \(C_T\to\rho_n m_{\mathrm{ph}}k_BT\), respectively~\cite{PhysRevA.81.023623,PhysRevB.93.134511}. The equilibrium longitudinal-sum rule dictates that the density of the longitudinal response \(\rho_s + \rho_n\) matches the physical total density \(\rho\) obtained, for example, from correlation functions. This allows us to define the superfluid fraction
\begin{equation}
\frac{\rho_s}{\rho_s + \rho_n}=1-\lim_{k\to0}\frac{C_T(k)}{C_L(k)}.
\label{eq:superfluid_fraction}
\end{equation}
In open systems, fluctuations are set by dissipation channels rather than by a temperature, so the longitudinal-sum rule is not guaranteed. Instead, a rigorous superfluid density requires an explicit current response~\cite{Keeling_2011,Juggins_NatComm,PhysRevB.93.134511}. We therefore test the sum rule directly in Fig.~\ref{fig:sl_alpha}(a), showing that it holds below the transition at all detunings, while above the transition it breaks down for \(\Delta=-165 \, \mathrm{meV}\). At the same physical density for all detunings, \(\rho_s/(\rho_s+\rho_n)\) rises sharply across the transition even for a finite-size system, reminiscent of the equilibrium BKT jump~\cite{PhysRevLett.39.1201,PhysRevLett.40.1727}. As a consistency check, we compare the fitted \(\alpha\) with the equilibrium prediction \(\alpha_T=k_BT/(4\pi K_m\rho_s)\)~\cite{PhysRevLett.39.1201} using the temperature from fitting \(n_\mathbf{k}\) to a Bose--Einstein (BE) distribution in Fig.~\ref{fig:temperature_r6g}. Above threshold, the extracted photon temperatures are  \(T=312.6\), \(302.2\) and \(300.3\,\mathrm{K}\) for \(\Delta=-165\), \(-120\) and \(-80\,\mathrm{meV}\), respectively. Their increasing departure from the dye temperature is consistent with weaker thermalisation at larger red detuning. The fitted algebraic exponents from \(g^{(1)}(r)\) are systematically above the prediction \(\alpha_T\). Without interactions, density fluctuations are not suppressed, thus further reducing coherence in \(g^{(1)}(r)\). On the other hand, the exponents extracted from the phase--phase correlator \(\langle e^{i\left(\theta(\mathbf{r})-\theta(\mathbf{0})\right)}\rangle\) agree with \(\alpha_{T}\) at \(\Delta=-80 \, \mathrm{meV}\) as shown in Fig.~\ref{fig:sl_alpha}. In the ordered phase, \(\alpha_T/\alpha \approx 1.0, \, 1.1, \, 1.4\) at \(\Delta=-80, \, -120, \, -165 \,\mathrm{meV}\). Taken together, this indicates that the less red-detuned system lies substantially closer to equilibrium. 

\begin{figure}[ht]
  \centering
  \includegraphics[width=\linewidth]{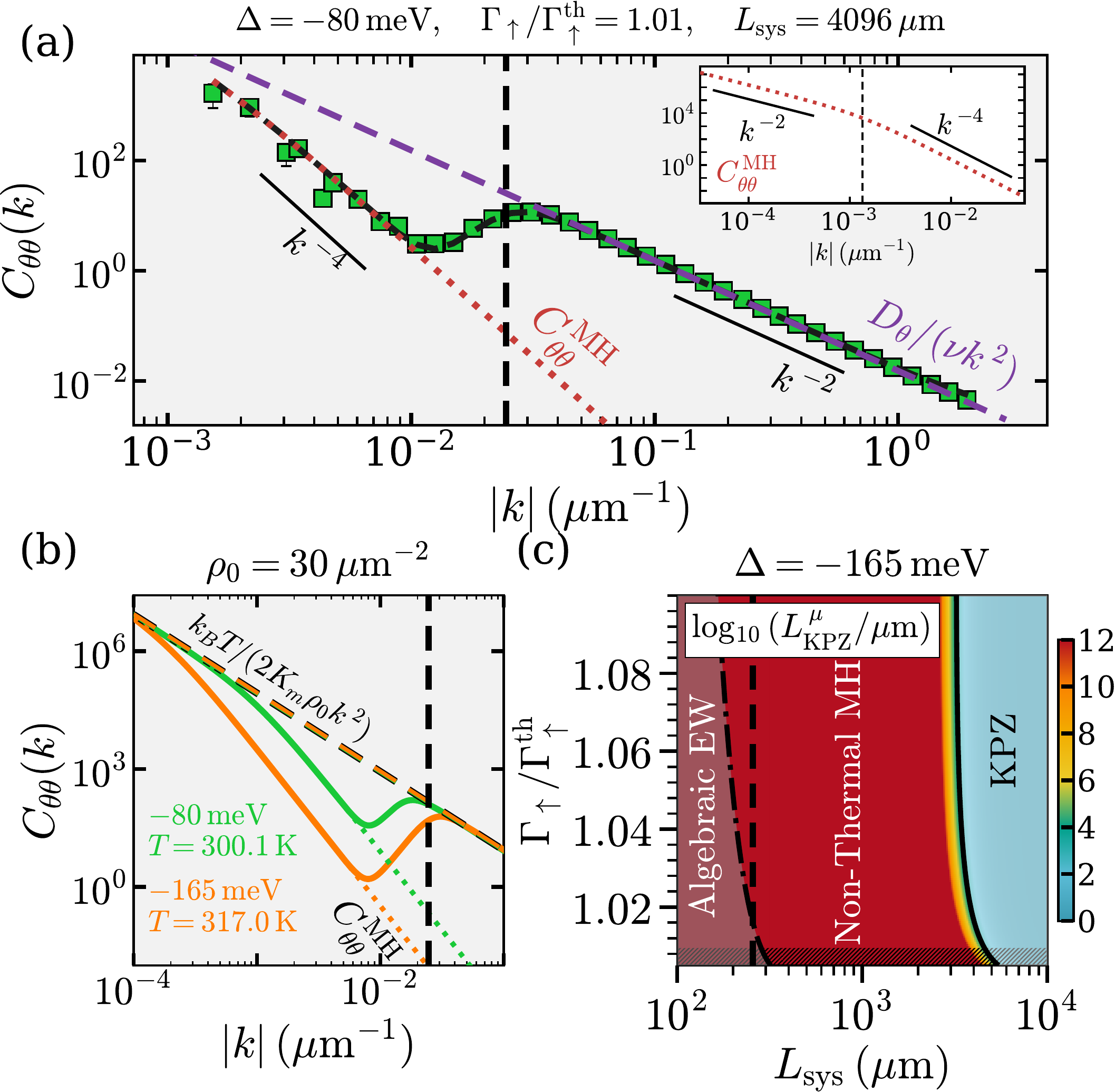}
\caption{{\bf Scale-dependent crossover of the phase.} (a) Phase correlator \(C_{\theta\theta}(k)\) (squares) and the full Gaussian theory (black dashed), with \(k^{-2}\) EW and \(k^{-4}\) MH overlays. The Gaussian phase-only prediction (red dotted, \(C_{\theta\theta}^{\mathrm{MH}}\)) agrees at small momenta. Inset: \(C_{\theta\theta}^{\mathrm{MH}}\) at lower momenta, showing the infrared crossover from \(k^{-4}\) to \(k^{-2}\) at \(k=\ell_{\times}^{-1}\). The purple dashed line indicates \(D_\theta/(\nu k^2)\) scaling, valid for \(k>2\pi/(256\,\mu\mathrm{m})\) (dashed vertical in all subfigures), the lowest momentum of Fig.~\ref{fig:g1_r}. (b) Gaussian theory for \(\rho_0=30\,\mu\mathrm{m}^{-2}\) for \(\Delta=-80\) and \(-165\,\mathrm{meV}\) (solid), with the thermal form \(k_BT/(2K_m\rho_0k^2)\) (dashed) and \(C_{\theta\theta}^{\mathrm{MH}}\). (c) \(L^{\mu}_{\mathrm{KPZ}}\) versus system size \(L_{\mathrm{sys}}\) and drive. The algebraic EW region is taken from the crossover from EW to MH, below which every resolved mode lies on the thermal branch. The solid line marks \(L^{\mu}_{\mathrm{KPZ}}=L_{\mathrm{sys}}\).}
  \label{fig:kpzobservability}
\end{figure}

\prlsec{The Kuramoto--Sivashinsky Low-Energy Theory}
For the low-energy theory, we expand the rates to \(O(k^2)\), \(\Gamma(-\delta_{\mathbf k})\simeq\Gamma^{\mathrm e}_{\omega_c}\) and \(\Gamma(\delta_{\mathbf k})\simeq\Gamma^{\mathrm a}_{\omega_c}(1+\beta K_mk^2)\)~\cite{PhysRevLett.125.215301,PhysRevA.104.043516}. Eq.~\eqref{eq:fulldyeequations} can be expressed in real space with \(\psi_j\) and \(f_j\), recovering a model consistent with those introduced in Ref.~\cite{PhysRevA.101.043814}. The linear expansion gives rise to a dissipative momentum correction set by the relaxation coefficient \(\kappa=\tfrac{\beta}{2}\Gamma^{\mathrm a}_{\omega_c}M(1-f)\), whose value at \(f_0\) is \(\kappa_0\). For fluctuations around uniform and static saddle points for both density \(\rho_{0}\) and molecular occupation \(f_{0}\), the dynamics is dominated by the soft phase mode from the global \(\mathrm{U}(1)\) symmetry, while photon density and molecular fluctuations remain non-hydrodynamic. In the long-wavelength and low-frequency limit, these gapped modes can be integrated out to obtain an effective theory for the gapless sector, given by
\begin{equation}
\partial_{t}\theta= \nu \nabla^{2}\theta - \sigma \nabla^{4} \theta \, + \dfrac{\lambda_{\mathrm{KPZ}}}{2} {(\nabla\theta)}^{2} + \sqrt{2 D_{\theta}}\, \xi_{\theta},
\label{eq:kardarparisizhangequationwithhyperviscous}
\end{equation}
where \(\xi_{\theta}\) is a unit-variance Gaussian white noise. The coefficients are functions of the microscopic parameters, 
\begin{equation}
\begin{gathered}
    \nu
    =
    \kappa_0 K_m,
    \qquad
    \lambda_{\mathrm{KPZ}}
    =
    -2K_m,
    \\[1.2ex]
    \sigma
    =
    \frac{
        K_m^2
        \left[
            \left(
                \Gamma_{\omega_c}^{\mathrm a}
                +
                \Gamma_{\omega_c}^{\mathrm e}
            \right)\rho_0
            +
            \Gamma_{\uparrow}
            +\Gamma_{\downarrow}
        \right]
    }{
        \gamma
        \left(
            \Gamma_{\omega_c}^{\mathrm a}
            +
            \Gamma_{\omega_c}^{\mathrm e}
        \right)\rho_0
    },
    \qquad
    D_{\theta}
    =
    \frac{\Sigma_{\psi,0}}{4\rho_0}.
\end{gathered}
\label{eq:nkse_parameters}
\end{equation}
Here, \(\Sigma_{\psi,0}=\tfrac12[\gamma+M(\Gamma^{\mathrm e}_{\omega_c}f_0+\Gamma^{\mathrm a}_{\omega_c}(1-f_0))]\) is the local photon noise variance at the saddle point. Eq.~\eqref{eq:kardarparisizhangequationwithhyperviscous} should be understood as an asymptotic infrared description in the ordered regime rather than at all length scales. At experimentally accessible momenta, for example \(k>2\pi/(256 \, \mu\mathrm{m})\) in Fig.~\ref{fig:kpzobservability}, the correlations are instead described by the full Gaussian theory, including density and molecular fluctuations. The phase--phase correlator obeys an emergent fluctuation--dissipation relation, taking the EW form \(D_\theta/(\nu k^2)= k_BT_{\mathrm{eff}}/(2K_m\rho_0 k^2)\) with \(\tfrac12k_BT_{\mathrm{eff}}\) per phase mode from equipartition. Fitting gives \(T_{\mathrm{eff}}=300.1\) and \(317.0\,\mathrm{K}\) for \(\Delta = -80 \, \mathrm{meV}\) and \(-165 \, \mathrm{meV}\). However, at lower momenta the density and molecular fluctuations can be integrated out, leading to a crossover to Mullins--Herring (MH) \(k^{-4}\) hyperviscous \(\sigma\)-dominated dynamics. The correlator \(C_{\theta\theta}(k)\) has a local maximum at \(k_{b}\sim \kappa_{0}^{-1/6}\), which determines the onset of non-thermal behaviour, and then dips before crossing over to MH. For the densities examined, the non-thermal regime enters the \(256\,\mu\mathrm{m}\) box at \(\Delta=-165\, \mathrm{meV}\) just above the transition, but not at \(-80\,\mathrm{meV}\). Beyond \(\ell_\times=(\sigma/\nu)^{1/2}\) the Gaussian theory would restore the EW scaling~\cite{PhysRevB.53.8071,PhysRevB.91.045301}.

At longer scales, the nonlinearity drives a crossover from Gaussian MH to KPZ scaling before the restoration of EW scaling~\cite{PhysRevX.5.011017, widmann2025observationkardarparisizhanguniversalscaling}. We estimate its onset by introducing a phenomenological scale-dependent coupling
\begin{equation}
    g(\mu,\,d)= \dfrac{\lambda_{\mathrm{KPZ}}^{2} D_{\theta}}{{(\nu + \sigma \mu^{2})}^{3}}\mu^{d-2},
\end{equation}
where \(d\) is the spatial dimension and \(\mu=2\pi/L_{\mathrm{sys}}\) is the lowest momentum scale set by the system size, shown in Fig.~\ref{fig:kpzobservability}(c). In two dimensions, KPZ correlations are expected beyond \(L^{\mu}_{\mathrm{KPZ}}\sim \ell_{0}\exp[8\pi/g(\mu,d)]\)~\cite{PhysRevB.94.104520}. We estimate this to be \(10^{3}\)--\(10^{4}\,\mu\mathrm{m}\), substantially larger than experimental scales. Restoring compactness introduces vortices, which in two dimensions are expected to unbind at a competing scale, affecting the KPZ order~\cite{PhysRevX.5.011017,PhysRevB.94.104520}. 

\prlsec{Conclusion}
We show that a two-dimensional Bose gas without Hamiltonian interactions can undergo a BKT transition, supported instead by its dissipative coupling to a reservoir. Coherence in a Bose gas therefore need not be set by Hamiltonian interactions. We develop a new phase-space formulation, derived from the quantum master equation with filtered fields. This formulation retains photon coherence, while keeping the measured absorption and emission spectra of the dye. It thus establishes a unified framework for exploring a broader range of phenomena in photon--dye systems. Without interactions, the phase shows a hierarchy of scaling regimes, distinguishing the photon gas from other driven-dissipative systems~\cite{PhysRevX.5.011017,Fontaine_2022}. At short length scales, the dye thermalises each mode through the KS relation and the phase satisfies an emergent fluctuation--dissipation relation with EW scaling, supporting algebraic order and a finite superfluid fraction. At longer scales, non-thermal behaviour emerges with the onset of hyperviscous scaling, before the phase ultimately flows towards KPZ universality far beyond experimental scales. The detuning sets the scale at which non-thermal behaviour emerges, and thus controls how closely the transition follows equilibrium BKT.

\begin{acknowledgements}
\prlsec{Acknowledgements} We thank Martin Weitz and Michiel Wouters for engaging and thoughtful discussions on photon BECs. We gratefully acknowledge financial support from the Engineering and Physical Sciences Research Council: Grants No. EP/V026496/1 and No. EP/S019669/1 (M.H.S.), No. EP/T517793/1 (H.W.), and No. EP/W524335/1 (W.B.). The authors acknowledge the use of the LCN HPC facilities and associated support services in the completion of this work. AI was used in the development of integration and analysis code routines. The authors take full responsibility for the results, text, and numerical codes.
\end{acknowledgements}

\bibliographystyle{apsrev4-2}
\bibliography{bib_final}
\clearpage
\section{End Matter}

\begin{figure}[b]
  \centering
  \includegraphics[width=\linewidth]{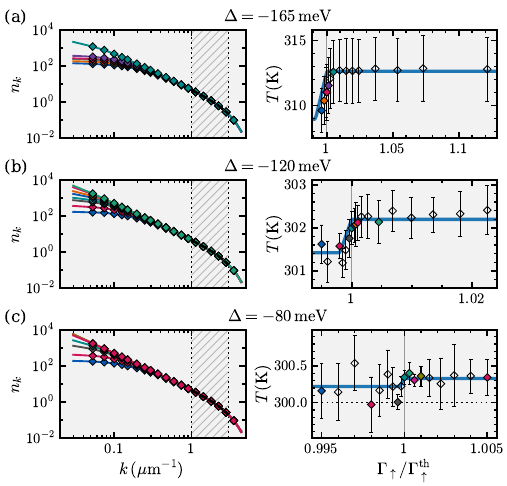}
  \caption{{\bf Temperature of the photon tail.} Left column: BE fits to the photon tail of \(n_{\mathbf{k}}\) in the window \(1\le k \le 3\, \mu \mathrm{m}^{-1}\). Right column: \(T\) across threshold. The blue curve is taken from the fit of the mean-field stationary distribution Eq.~\eqref{eq:becphoton}. The dotted line in (c) marks the dye temperature, \(300\,\mathrm{K}\).}
  \label{fig:temperature_r6g}
\end{figure}
\begin{figure}[b]
  \centering
  \includegraphics[width=\linewidth]{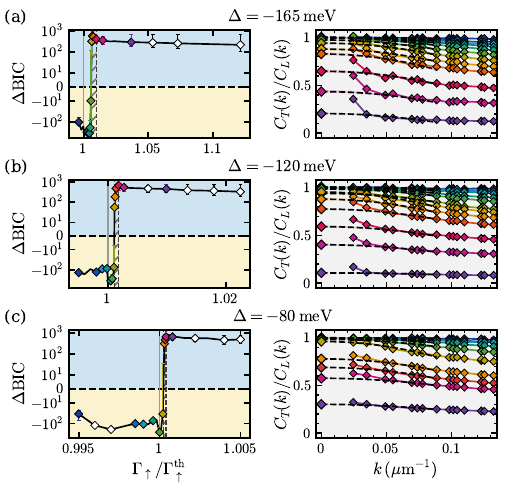}
  \caption{{\bf Fit diagnostics of Fig.~\ref{fig:g1_r}.} Left column: \(\Delta\mathrm{BIC}\) of the algebraic and exponential fits to \(g^{(1)}(r)\) with positive values (blue) favouring the power law. The hatched band marks the transition region from the crossover to the first pump with \(\alpha<1/4\). Right column: \(C_T(k)/C_L(k)\) for the coloured pumps \(\Gamma_{\uparrow}\) in Fig.~\ref{fig:g1_r}, with fits \(C_0+a_2k^2\) (dashed) giving the superfluid fraction \(\rho_s/(\rho_s+\rho_n)=1-C_0\), assuming the longitudinal-sum rule.}
\label{fig:bic_currents}
\end{figure}

\prlsec{Photon Gas Temperature} In equilibrium, the algebraic exponent \(\alpha=k_BT/(4\pi K_m\rho_s)\)~\cite{PhysRevLett.39.1201} is set by the superfluid density and the temperature, taken from the photon occupations \(n_{\mathbf{k}} = \langle |\alpha_{\mathbf{k}}|^2\rangle - 1/2\). Eq.~\eqref{eq:fulldyeequations} gives the stationary mean-field occupation
\begin{equation}
n_{\mathbf k}=\frac{1}{e^{\beta(K_mk^2-\mu)}-1+\tilde\gamma_{\mathbf k}},
\qquad
\tilde\gamma_{\mathbf k}\equiv\frac{\gamma}{M f_0\,\Gamma(-\delta_{\mathbf k})},
\label{eq:becphoton}
\end{equation}
with chemical potential \(\beta\mu=\ln[{f_0}/({1-f_0})]-\beta\Delta \), where we used the KS relation. The dimensionless loss parameter \(\tilde{\gamma}_{\mathbf{k}}\) determines the departure from a BE distribution. Absorption and emission rates of the molecules in the Rhodamine 6G dye satisfy the KS relation at \(300\,\mathrm{K}\). The theoretical temperature, denoted in blue in Fig.~\ref{fig:temperature_r6g}, is extracted by fitting a BE distribution to Eq.~\eqref{eq:becphoton} with \(f_{0} = \Gamma_{\uparrow}/(\Gamma_{\uparrow}+ \Gamma_{\downarrow})\) below threshold, and from Eq.~\eqref{eq:f0} otherwise. The theory and simulations are consistent, both showing weaker thermalisation at larger red detuning~\cite{PhysRevA.91.033826}.  

\prlsec{Bayesian Information Criterion} For each pump, \(g^{(1)}(r)\) is fitted with both an algebraic \(a\,r^{-\alpha}\) and exponential \(b\,e^{-r/\xi}\) form, using the standard error \(\sigma_r\) across trajectories and time samples. Below threshold, we exclude the points where \(g^{(1)}(r) < 10^{-3}\). We compare algebraic and exponential fits using the Bayesian Information Criterion~\cite{Schwarz1978,Sethna_2022,comaron2020BKT}. We assume Gaussian errors with standard deviations \(s \sigma_r\), where \(s 
\) is an overall scale fitted to each model since the standard error \(\sigma_{r}\) treats different \(r\) as independent. For each model we define the weighted residual sum of squares \(\chi^2 = \sum_{r}\left[g^{(1)}(r)-f(r)\right]^2/\sigma_{r}^{2}\). Since both models have two free parameters, the difference in their BIC can be neatly expressed as 
\begin{equation}
\Delta\mathrm{BIC}\equiv\mathrm{BIC}_{\mathrm{exp}}-\mathrm{BIC}_{\mathrm{alg}}=N\ln\frac{\chi^2_{\mathrm{exp}}}{\chi^2_{\mathrm{alg}}},
\end{equation}
where \(N\) here is the number of points in the fit window. Positive (negative) \(\Delta\mathrm{BIC}\) favours algebraic (exponential) decay. To assess the sensitivity to the fit window, the window edges are shifted by \(\pm15\%\) of the total window width. The error bars in Fig.~\ref{fig:bic_currents} span the \(16\)th to \(84\)th percentiles of the resulting values.
\begin{figure}[t]
  \centering
  \includegraphics[width=\linewidth]{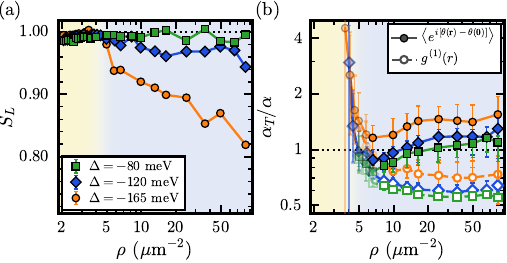}
  \caption{{\bf Sum rule and stiffness.} (a) Longitudinal sum rule \(S_L\) across the transition. (b) Ratio of the equilibrium exponent \(\alpha_T=k_BT/(4\pi K_m\rho_s)\) to the fitted exponent \(\alpha\) of the phase--phase correlator (filled markers, solid lines), and \(g^{(1)}(r)\) (open markers, dashed lines).}
  \label{fig:sl_alpha}
\end{figure}

\prlsec{Current--Current Correlator and Sum Rules} The observable of interest is the quantum current \(\hat{\mathbf J}(\mathbf k)\), whose particle current density is \(2K_m\hat{\mathbf J}\). Its mode expansion is
\begin{equation}
    \hat{\mathbf{J}}(\mathbf{k}) = \sum_{\mathbf{q}\in P} \left(\mathbf{q} + \dfrac{\mathbf{k}}{2}\right) \hat{a}_{\mathbf{q}}^{\dagger} \hat{a}_{\mathbf{q}+ \mathbf{k}},
\label{eq:J_op}
\end{equation}
where \(P\) denotes modes retained below the \(100 \, \mathrm{meV}\) energy cutoff. We decompose the current--current correlator into its longitudinal and transverse components, 
\begin{equation}
\begin{aligned}
C_{L}(\mathbf{k})&=\frac{1}{A}\big\langle\hat{J}_{L}(\mathbf{k})\,\hat{J}_{L}^{\dagger}(\mathbf{k})\big\rangle,&\hat{J}_{L}(\mathbf{k})&=\hat{\mathbf{k}}\cdot\hat{\mathbf{J}}(\mathbf{k}),\\
C_{T}(\mathbf{k})&=\frac{1}{A}\big\langle\hat{J}_{T}(\mathbf{k})\,\hat{J}_{T}^{\dagger}(\mathbf{k})\big\rangle,&\hat{J}_{T}(\mathbf{k})&=(\hat{\mathbf{z}}\times\hat{\mathbf{k}})\cdot\hat{\mathbf{J}}(\mathbf{k}).
\end{aligned}
\label{eq:CLCT_def}
\end{equation}
The correlators are averaged over trajectories, time windows, and momentum shells \(|\mathbf k|\). Labelling the components as \(e=L,\,T\), each decomposed quantum current is \(\hat J_e(\mathbf k)=\sum_{\mathbf q}w_{\mathbf q}\,\hat a^\dagger_{\mathbf q}\hat a_{\mathbf q+\mathbf k}\) with \(w_{\mathbf q}=(\mathbf q+\mathbf k/2)\cdot\hat e\). Following Refs.~\cite{Polkovnikov2010,PolkovnikovBoulder2013}, we use the Wigner--Weyl phase-space representation, in which the current--current correlator is obtained by averaging the Weyl symbol of the operator product, \(C_{e}(\mathbf{k})=\langle \hat J_e(\mathbf{k})\hat{J}_e^{\dagger}(\mathbf{k})\rangle/A\). Its Weyl form reads
\begin{equation}
     \big(\hat J_e(\mathbf{k}) \hat{J}_e^{\dagger}(\mathbf{k})\big)_W=\left|j_e(\mathbf{k})\right|^2 + \dfrac{1}{2}\sum_{\mathbf{q}}w_{\mathbf q}^2\left(|\alpha_\mathbf{q}|^2 - |\alpha_{\mathbf{q}+\mathbf{k}}|^2 - \dfrac{1}{2}\right),
\label{eq:JJ_symbol}
\end{equation}
where \(j_e(\mathbf{k})= \big(\hat J_e(\mathbf{k})\big)_{W}\) is the Weyl symbol of the projected current, \(j_{e}(\mathbf{k}) = \sum_{\mathbf{q}}w_{\mathbf q}\,\alpha_\mathbf{q}^{*} \alpha_{\mathbf{q}+\mathbf{k}}\). Here we omit the half-quantum correction at \(\mathbf k=\mathbf0\). The additional terms in Eq.~\eqref{eq:JJ_symbol} account for operator ordering. For an isotropic state, \(n_{-\mathbf q}=n_{\mathbf q}\), the term involving \(|\alpha_{\mathbf q}|^2-|\alpha_{\mathbf q+\mathbf k}|^2\) vanishes in expectation. The longitudinal and transverse correlators therefore reduce to
\begin{equation}
C_e(\mathbf k)=\frac1A\Big[\big\langle|j_e(\mathbf k)|^2\big\rangle_W-\frac14\sum_{\mathbf q}w_{\mathbf q}^2\Big],
\label{eq:Ce_wigner}
\end{equation}
where \(\langle\,\cdot \,\rangle_{W}\) indicates averaging over the Wigner ensemble using Monte Carlo sampling. In equilibrium, the longitudinal-sum rule relates the long-wavelength longitudinal response to the total density \(2K_m\beta\,C_L(k\to0)=\rho\). We define the ratio,
\begin{equation}
    S_L=\frac{2K_m\beta\,C_L(k\to0)}{\rho}\xrightarrow[\text{eq.}]{} 1,
\label{eq:sl_sym}
\end{equation}
where \(\beta=1/k_BT_{\mathrm{fit}}\) is determined from the photon tail temperature. In Fig.~\ref{fig:sl_alpha}(a), \(S_L\approx 1\) holds below the transition, where the gas exhibits effectively ideal, vortex-dominated behaviour. Above the threshold for \(\Delta=-165 \,\mathrm{meV}\), \(S_{L}\) departs from this equilibrium behaviour, but remains approximately unity for \(\Delta=-80 \, \mathrm{meV}\). 

\begin{figure}[t]
  \centering
  \includegraphics[width=\linewidth]{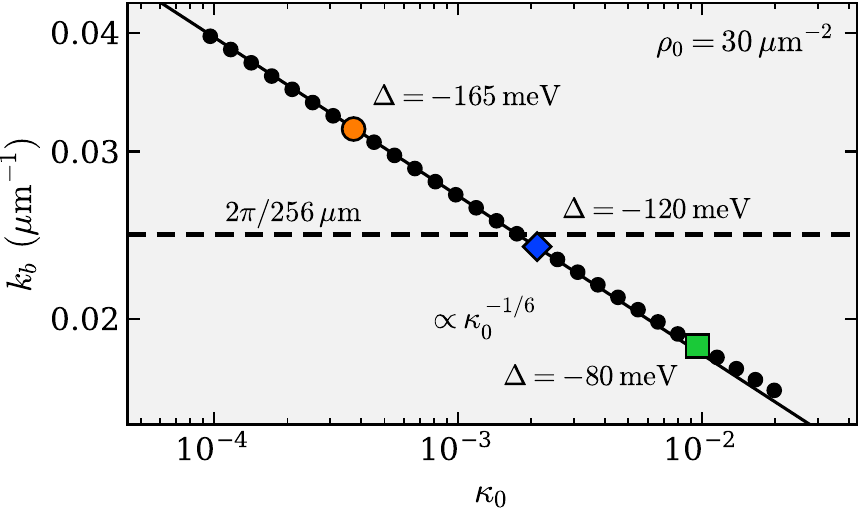}
  \caption{{\bf Onset of non-thermal behaviour.} The local maximum \(k_b\) of the full Gaussian \(C_{\theta\theta}(k)\) at fixed \(\rho_0=30\,\mu\mathrm{m}^{-2}\) versus the momentum-dependent relaxation \(\kappa_0\).  \(k_b \sim \kappa_0^{-1/6}\) is overlaid. Fig.~\ref{fig:g1_r} detunings are shown in colour. The horizontal line shows the momentum scale \(k=2\pi/(256\,\mu\mathrm{m})\).}
  \label{fig:kb_kappa}
\end{figure}

\prlsec{Gaussian Correlations} In the following, we discuss the emergence of algebraic order in the Edwards--Wilkinson and Mullins--Herring limits for the phase-only theory. The Gaussian two-point correlator is 
\begin{equation}
    C_{\theta \theta } (\mathbf k, \omega) = \dfrac{2D_{\theta}}{\omega^2 + \lambda(k)^2},
\label{eq:two_point_correlator}
\end{equation}
with \(\lambda(k) = \nu k^2+\sigma k^4\). The correlator behaves as EW for \(r \gg \ell_{\times}\) and  MH for \(r \ll \ell_{\times}\). Neglecting density fluctuations, the real-space correlator \(g^{(1)}(r) \sim \exp\!\left\{-\tfrac{1}{2}\left\langle{(\theta(t,r)-\theta(t,0))}^2\right\rangle\right\}\) takes the forms
\begin{equation}
\begin{aligned}
g^{(1)}(r) \sim
\begin{cases}
\displaystyle
e^{
-\frac{D_{\theta} r^2}{8\pi\sigma}
\ln\left({\ell_{\times}}/{r}\right)
},
& r\ll \ell_{\times}\,,
\\[0.2em]
\displaystyle
r^{-\tfrac{D_{\theta}}{2\pi\nu}},
& r\gg \ell_{\times}\,.
\end{cases}
\end{aligned}
\end{equation}
In the absence of any momentum-dependent absorption and emission, the long-wavelength Gaussian theory scales as \(k^{-4}\), since \(\nu \sim \kappa_{0}\) vanishes, which is incompatible with BKT algebraic coherence. We note that for \(k > k_{b}\), the full theory, including density and molecular fluctuations, returns to the thermal branch \(D_{\theta}/(\nu k^2)\). In Fig.~\ref{fig:kb_kappa}, we plot the momentum scale for this local maximum of \(C_{\theta\theta}(k)\) from numerically solving the Gaussian theory, showing that it scales as \(k_b \sim \kappa_{0}^{-1/6}\). If the lowest momentum modes within the system lie below \(k_b\), they depart from the thermal behaviour generated from the mode-by-mode KS relation.  
\end{document}


\title{SUPPLEMENTAL MATERIAL:\texorpdfstring{\\}{ }Berezinskii--Kosterlitz--Thouless Transition in a Non-Interacting Bose Gas}
\author{Harvey~Weinberger\,\orcidlink{0009-0005-3958-9558}}
 \email[Corresponding author: ]{harvey.weinberger.22@ucl.ac.uk}
 \affiliation{Department of Physics and Astronomy, \href{https://ror.org/02jx3x895}{University College London}, Gower Street, WC1E 6BT London, United Kingdom}
\author{Wojciech~Bukalski\,\orcidlink{0009-0005-9515-5906}}
 \affiliation{Department of Physics and Astronomy, \href{https://ror.org/02jx3x895}{University College London}, Gower Street, WC1E 6BT London, United Kingdom}
\author{Marzena~H.~Szyma\'nska\,\orcidlink{0000-0002-2785-7157}}
 \affiliation{Department of Physics and Astronomy, \href{https://ror.org/02jx3x895}{University College London}, Gower Street, WC1E 6BT London, United Kingdom}
\date{\today}

\maketitle

\onecolumngrid

In this Supplemental Material, we provide further details supporting the main letter. The discussion is organised as follows: Sec.~\ref{sec:tw} derives the coupled phase-space equations for \((\alpha_{\mathbf{k}},\alpha_{\mathbf{k}}^{*},f)\) as a truncated Moyal expansion of the full quantum spin-boson model of Ref.~\cite{PhysRevA.93.013829} under the rapid molecular decoherence approximation; Sec.~\ref{sec:A} compares the behaviour obtained using the full rates, taken from Rhodamine 6G data~\cite{Schmitt2024Rhodamine6G}, to those obtained using the linear approximation employed in Ref.~\cite{PhysRevA.101.043814}; Sec.~\ref{sec:B} examines the mean-field properties of the photon--dye molecular system; Sec.~\ref{sec:C} focuses on the Gaussian fluctuations on top of the homogeneous mean field, including solving the Lyapunov equation for the two-point correlators; Sec.~\ref{sec:D} presents the controlled momentum expansion of the full theory to integrate out the non-hydrodynamic modes and project onto the gapless manifold. The resulting phase dynamics follows a noisy, but stable, Kuramoto--Sivashinsky equation (nKSE). 

\section{Truncated Wigner Derivation of the Molecular--Photon Equations}
\label{sec:tw}
In this section, we derive the phase-space equations in Eq.~(3), starting from the non-secular Redfield equation of Keeling and Kirton~\cite{PhysRevA.93.013829}. The resulting dynamics describe a Wigner field coupled to a classical molecular reservoir. Throughout, the Lindblad superoperator acting on a density matrix \(\hat \rho\) is defined \(\Lc[\hat X,\hat\rho]=2\hat X\hat\rho \hat X^\dagger-\{\hat X^\dagger \hat X,\hat\rho\}\).

\subsection{Molecular-Dye Redfield Equations}
We approximate the underlying continuum photon field in the transverse plane by discretising the area \(A=L^2\) into \(N_{s}=N^2\) uniform cells with area \(d_{A}\), each centred at position \(\mathbf{x}_{j}\). This discretisation is shown in Fig.~\ref{sfig:tw_lattice}(a), where we additionally impose periodic boundary conditions. The cavity eigenmodes are plane waves \(u_{\kk}(\xx_{j})=e^{i\kk\cdot\xx_j}/\sqrt{A}\), with discrete momenta \(\kk = \left({2\pi n_{x}}/{L},{2\pi n_{y}}/{L}\right) \in \Lambda\, , \, (n_{x},n_y) \in \{-N/2,\dots,N/2-1\}\). These modes satisfy the lattice orthonormality and completeness relations
\begin{equation}
d_A\sum_j u^*_{\kk}(\xx_j)u_{\qq}(\xx_j)=\delta_{\kk\qq},
\qquad
\sum_{\kk\in\Lambda}u_{\kk}(\xx_i)u^*_{\kk}(\xx_j)=\frac{\delta_{ij}}{d_A}.
\label{eq:tw_completeness}
\end{equation}
The local photon field operators \(\hat\psi_j=\sum_{\kk\in\Lambda}u_{\kk}(\xx_j)\hat a_{\kk}\) satisfy the discrete canonical commutation relation \([\hat\psi_i,\hat\psi^\dagger_j]=\delta_{ij}/d_A\). Each cell contains a \emph{reservoir} of \(N_c=Md_A\) two-level dye molecules coupled incoherently to the photon field. 
\begin{figure}[t]
\centering
\begin{minipage}[t]{0.32\textwidth}
{\raggedright(a)\par}\centering
\begin{tikzpicture}[x={(0.92cm,0cm)},y={(0.48cm,0.30cm)},z={(0cm,0.72cm)},>=Stealth,font=\small]
  \fill[blue!20] (2,1,0) -- (3,1,0) -- (3,2,0) -- (2,2,0) -- cycle;
  \foreach \n in {0,...,4}{
    \draw[black!50] (\n,0,0) -- (\n,4,0);
    \draw[black!50] (0,\n,0) -- (4,\n,0);}
  \draw[->,thick,black!80] (0,1.6,0) -- (0,2.4,0);
  \draw[->,thick,black!80] (4,1.6,0) -- (4,2.4,0);
  \draw[->>,thick,black!80] (1.6,0,0) -- (2.4,0,0);
  \draw[->>,thick,black!80] (1.6,4,0) -- (2.4,4,0);
  \foreach \cx/\cy in {2/1,3/1,3/2,2/2}
    \draw[dashed,black!45] (\cx,\cy,0) -- (\cx,\cy,1.9);
  \filldraw[fill=orange!30,draw=orange!70!black,thick] (2,1,1.9) -- (3,1,1.9) -- (3,2,1.9) -- (2,2,1.9) -- cycle;
  \node[right] at (3.15,1.5,1.9) {\(N_c=Md_A\)};
  \foreach \mx/\my/\st in {2.22/1.72/1,2.5/1.28/0,2.78/1.62/1,2.36/1.42/0,2.68/1.85/0,2.82/1.2/1,2.14/1.18/0}{
    \ifnum\st=1 \fill[black!80] (\mx,\my,1.9) circle (1.4pt);
    \else \filldraw[fill=white,draw=black!80] (\mx,\my,1.9) circle (1.4pt);\fi}
  \draw[black!70] (2.22,1.72,1.9) -- (1.95,2.25,2.45) node[above,inner sep=1pt] {\(\rr_i\)};
  \fill (2.5,1.5,0) circle (1.6pt);
  \draw[<-,black!70] (2.75,1.2,0) -- (4.3,0.5,0) node[right] {\(\hat\psi_j\) at \(\xx_j\)};
  \draw[|<->|,black!70] (0,-0.45,0) -- (4,-0.45,0) node[midway,below] {\(L\)};
\end{tikzpicture}
\end{minipage}\hfill
\begin{minipage}[t]{0.31\textwidth}
{\raggedright\hspace*{-0.4cm}(b)\par}\centering\footnotesize
\renewcommand{\arraystretch}{1.1}\setlength{\tabcolsep}{5pt}
\begin{tabular}{ll}
    \toprule\toprule
    \textbf{Parameter} & \textbf{Value} \\
    \midrule
    \(M\) & \(2.73\times10^{6}\,\mu\mathrm{m}^{-2}\) \\
    \(\gamma\) & \(1.8\,\mathrm{ns}^{-1}\) \\
    \(\Gamma_{\downarrow}\) & \(0.25\,\mathrm{ns}^{-1}\) \\
    \(\Gamma^{\mathrm e}_{\omega_{c}}\) & \(6.38\times10^{-3}\,\mathrm{ns}^{-1}\,\mu\mathrm{m}^{2}\) \\
    \(T\) & \(300\,\mathrm{K}\) \\
    \(K_m=\hbar^2/2m_{\mathrm{ph}}\) & \(5.18\,\mathrm{meV}\,\mu\mathrm{m}^{2}\) \\
    \bottomrule
\end{tabular}
\end{minipage}\hfill
\begin{minipage}[t]{0.35\textwidth}
{\raggedright\hspace*{-0.4cm}(c)\par}\centering\footnotesize
\renewcommand{\arraystretch}{1.1}\setlength{\tabcolsep}{4pt}
\begin{tabular}{lccc}
    \toprule\toprule
    & \textbf{Fig.~2} & \textbf{Fig.~3} & \textbf{Fig.~4} \\
    \midrule
    Grid \(N^2\) & \(128^2\) & \(512^2\) & \(2048^2\) \\
    \(L\) (\(\mu\mathrm{m}\)) & \(64\) & \(256\) & \(4096\) \\
    \(\Delta x\) (\(\mu\mathrm{m}\)) & \(0.5\) & \(0.5\) & \(2\) \\
    \(\Delta t\) (ps) & \(2.5\) & \(2.5\) & \(2.5\) \\
    Run time (\(\mu\mathrm{s}\)) & \(0.4\) & \(0.3\)--\(2.85\) & \(2\) \\
    Trajectories & \(32\) & \(32\)--\(96\) & \(4\) \\
    \bottomrule
\end{tabular}
\end{minipage}
\caption{{\bf Lattice discretisation and simulation parameters.} (a) \(N_s=N^2\) cells of area \(d_A\) with periodic boundaries. Each cell holds a photon mode \(\hat\psi_j\) at \(\xx_j\), coupled incoherently to \(N_c=Md_A\) two-level molecules at positions \(\rr_i\) (orange), coarse-grained into the excited fraction \(f_j=M_j/N_c\). (b) Parameters, with photon mass \(m_{\mathrm{ph}}=6.7\times10^{-36}\,\mathrm{kg}\)~\cite{Kirton_2013,Klaers2010, PhysRevA.93.013829}. (c) Simulations of main-letter Figs.~2--4.}
\label{sfig:tw_lattice}
\end{figure}
Following a polaron transformation and Born--Markov elimination of the rovibrational modes~\cite{Kirton_2013}, the reduced photon--molecular dynamics follows the non-secular Redfield-type equation introduced in Ref.~\cite{PhysRevA.93.013829},
\begin{equation}
\begin{aligned}
\partial_t\hat\rho={}&-i[\hat H_0,\hat\rho]+\frac{\gamma}{2}\sum_{\kk}\Lc[\hat a_{\kk},\hat\rho]+\frac{\Gamma_{\uparrow}}{2}\sum_i\Lc[\hat\sigma_i^+,\hat\rho]+\frac{\Gamma_{\downarrow}}{2}\sum_i\Lc[\hat\sigma_i^-,\hat\rho]\\
&+\sum_{i,\kk,\qq}\Big\{u^*_{\qq}(\rr_i)u_{\kk}(\rr_i)\left(\Upsilon(\delta_{\kk})\big[\hat a_{\kk}\hat\sigma_i^+\hat\rho,\hat a^\dagger_{\qq}\hat\sigma_i^-\big]+\Upsilon(-\delta_{\qq})\big[\hat a^\dagger_{\qq}\hat\sigma_i^-\hat\rho,\hat a_{\kk}\hat\sigma_i^+\big]\right)+\mathrm{H.c.}\Big\}.
\end{aligned}
\label{eq:tw_redfield}
\end{equation}
The non-interacting Hamiltonian in the \(\omega_{\mathrm{ZPL}}\) frame is \(\hat H_0=\sum_{\kk}\delta_{\kk}\hat a^\dagger_{\kk}\hat a_{\kk}\), with detunings \(\delta_{\kk}=\omega_{\kk}-\omega_{\mathrm{ZPL}}=\Delta+K_mk^2\) and \(\Delta=\omega_c-\omega_{\mathrm{ZPL}}\). The complex response function \(\Upsilon(\delta_\kk)=\tfrac12\Gamma(\delta_\kk)+iS(\delta_\kk)\) determines the molecular absorption \(\Gamma(\delta_\kk)\) and emission \(\Gamma(-\delta_\kk)\) rates, which satisfy the Kennard--Stepanov (KS) relation \(\Gamma(\delta_\kk)=e^{\beta\delta_\kk}\Gamma(-\delta_\kk)\)~\cite{Kirton_2013}. In addition, we have molecular driving and incoherent decay into non-cavity modes with rates \(\Gamma_{\uparrow}\) and \(\Gamma_{\downarrow}\). Since the eigenmodes \(u_{\kk}\propto A^{-1/2}\) carry dimension of inverse square-root of area, \(\Gamma(\pm\delta_{\kk})\) carries units of rate \(\times\) area and \(M\Gamma(\pm\delta_{\kk})\) is the physical rate per photon. All parameters, with their units made explicit, are contained in Fig.~\ref{sfig:tw_lattice}(b). 

We briefly comment on the diagonal approximation \(\kk=\qq\). In this approximation for plane waves \(|u_{\kk}(\rr_i)|^2=1/A\), so that each photon mode couples to the spatially averaged molecular population. Consequently, each individual \(\kk\)-mode has its own \(\mathrm{U}(1)\) symmetry. The diagonal approximation therefore fails to account for reservoir-induced intermode phase coupling. Instead, the non-secular Redfield equation retains explicit intermode couplings, but is not guaranteed to be completely positive. To motivate a completely positive quantum evolution as our starting point, we follow the geometric--arithmetic master equation (GAME) framework~\cite{Davidovi__2020}. For each molecule \(i\), the absorption contribution can be written in the form of a Lindblad-like dissipator \(\sum_{\kk\qq}\Gamma_{\kk\qq}\big(\hat X_{\kk}\hat\rho \hat X^\dagger_{\qq}-\tfrac12\{\hat X^\dagger_{\qq}\hat X_{\kk},\hat\rho\}\big)\) with an effective Hamiltonian Lamb shift, where \(\hat X_{\kk}=u_{\kk}(\rr_i)\hat a_{\kk}\hat\sigma^+_i\) and \(\Gamma_{\kk\qq}=\Upsilon(\delta_{\kk})+\Upsilon^*(\delta_{\qq})=\sqrt{\Gamma(\delta_{\kk})\Gamma(\delta_{\qq})}+\varphi_{\kk\qq}\), with
\begin{equation}
\varphi_{\kk\qq}=\frac12\left(\sqrt{\Gamma(\delta_{\kk})}-\sqrt{\Gamma(\delta_{\qq})}\right)^2+i\big[S(\delta_{\kk})-S(\delta_{\qq})\big].
\end{equation}
The GAME framework replaces the dissipative rate \(\Gamma_{\kk\qq}\) by the geometric mean \(\sqrt{\Gamma(\delta_{\kk})\Gamma(\delta_{\qq})}\), producing a positive-semidefinite coefficient matrix while retaining off-diagonal couplings. Neglecting the Hamiltonian Lamb shift, spontaneous absorption and emission jump operators can be expressed compactly in terms of the filtered photon fields \(\hat A(\rr)=\sum_{\kk}u_{\kk}(\rr)\sqrt{\Gamma(\delta_{\kk})}\,\hat a_{\kk}\) and \(\hat E(\rr)=\sum_{\kk}u_{\kk}(\rr)\sqrt{\Gamma(-\delta_{\kk})}\,\hat a_{\kk}\). The resulting master equation,
\begin{equation}
\partial_t\hat\rho=-i[\hat H_0,\hat\rho]+\frac{\gamma}{2}\sum_{\kk}\Lc[\hat a_{\kk},\hat\rho]+\frac12\sum_i\Big\{\Gamma_{\uparrow}\Lc[\hat\sigma_i^+,\hat\rho]{}+\Gamma_{\downarrow}\Lc[\hat\sigma_i^-,\hat\rho]+\Lc\big[\hat A(\rr_i)\hat\sigma_i^+,\hat\rho\big]+\Lc\big[\hat E^\dagger(\rr_i)\hat\sigma_i^-,\hat\rho\big]\Big\},
\label{eq:tw_lindblad}
\end{equation}
is in the  Gorini--Kossakowski--Sudarshan--Lindblad form and generates completely positive, trace-preserving dynamics. This is our starting point for the phase-space derivation. 
\subsection{Diagonal Ansatz and Truncated Wigner Derivation}
In line with Ref.~\cite{PhysRevA.93.013829}, we neglect intermolecular coherences, owing to rapid dephasing from dye--solvent collisions, while retaining intermode photon coherences. We therefore assume that the molecules are initially diagonal, with mixed state
\begin{equation}
\hat\rho(t)=\sum_C\hat\rho_C(t)\otimes|C\rangle\langle C|,\qquad\mathrm{Tr}\,\hat\rho_C=P(C),
\label{eq:tw_ansatz}
\end{equation}
where \(C\in\{g,e\}^{\otimes N_{\mathrm{mol}}}\) specifies the molecular configuration, while \(\hat\rho_C\) is the unnormalised photon density operator conditioned on the configuration. Let \(n_i(C)\in\{0,1\}\) denote the excitation occupation of molecule \(i\) in configuration \(C\). The operators act on the corresponding spin states as
\begin{equation}
\begin{aligned}
\hat\sigma^+_i|C\rangle&=\big(1-n_i(C)\big)|C+\mathbf e_i\rangle,\\\hat\sigma^-_i|C\rangle&=n_i(C)\,|C-\mathbf e_i\rangle.
\label{eq:tw_spins}
\end{aligned}
\end{equation}
Inserting the ansatz into Eq.~\eqref{eq:tw_lindblad} and taking the diagonal matrix elements \(\langle C|\cdot|C\rangle\), we obtain a closed set of equations for the operators \(\hat\rho_{C}\). For instance, the molecular pump \(\tfrac{\Gamma_{\uparrow}}{2}\Lc[\hat\sigma_{i}^{+}, \hat\rho]\) contributes
\begin{equation}
    \Gamma_{\uparrow}n_i(C)\hat\rho_{C-\mathbf e_i}-\Gamma_{\uparrow}(1-n_i(C))\hat\rho_C.
\end{equation}
Similarly, the filtered absorption and emission operators \(\hat A(\rr_i)\hat\sigma^+_i\) and \(\hat E(\rr_i)^{\dagger}\hat\sigma^-_i\) couple configurations differing by one molecular excitation, with gain terms \(n_i(C)\hat A\hat\rho_{C-\mathbf e_i}\hat A^\dagger\) and loss terms \((1-n_i(C))\hat E^\dagger\hat\rho_{C+\mathbf e_i}\hat E\) respectively. These processes preserve diagonality in the molecular configurations, so the ansatz is closed under the Lindblad dynamics. Introducing the shorthand \(\hat A_i\equiv\hat A(\rr_i)\) and \(\hat E_i\equiv\hat E(\rr_i)\), we obtain
\begin{equation}
\begin{aligned}
\partial_t\hat\rho_C={}&\Lc_{\mathrm{ph}}\hat\rho_C+\textstyle\sum_i\Big\{n_i\big[\Gamma_{\uparrow}\hat\rho_{C-\mathbf e_i}+\hat A_i\hat\rho_{C-\mathbf e_i}\hat A_i^\dagger\big]-(1-n_i)\big[\Gamma_{\uparrow}\hat\rho_C+\tfrac12\{\hat A_i^\dagger\hat A_i,\hat\rho_C\}\big]\Big\}\\
&+\textstyle\sum_i\Big\{(1-n_i)\big[\Gamma_{\downarrow}\hat\rho_{C+\mathbf e_i}+{}\hat E_i^\dagger\hat\rho_{C+\mathbf e_i}\hat E_i\big]-n_i\big[\Gamma_{\downarrow}\hat\rho_C+{}\tfrac12\{\hat E_i\hat E_i^\dagger,\hat\rho_C\}\big]\Big\},
\end{aligned}
\label{eq:tw_conditional}
\end{equation}
where \(\Lc_{\mathrm{ph}}\) describes evolution under \(\hat H_0\) with cavity leakage \(\gamma\). We coarse grain the molecules into \(N_{s}\) cells, treating all of the molecules in cell \(j\) as indistinguishable and coupled only to the local photon field \(\hat \psi_{j}\). Each coarse-grained molecular configuration is then specified by its total excitation number \(\Mv=(M_1,\dots,M_{N_s})\). We define the unnormalised photon operator conditioned on the molecular excitation \(\mathbf{M}\)
\begin{equation}
    \hat\rho(\Mv)=\sum_{C\in C_\Mv}\hat\rho_C
\end{equation}
where \(C_\Mv\) defines the set of microscopic configurations with \(M_j\) excited molecules in each cell \(j\). The multiplicities are the number of molecules in ground and excited states in each cell \(j\), \(\sum_{i\in j}(1-n_i(C))=N_c-M_j\) and \(\sum_{i\in j}n_i(C)=M_j\), respectively. The terms changing configuration need more care since \(\hat\rho_{C\pm\mathbf e_i}\) depends on the particular molecule \(i\). We collect both sums by the initial configurations \(C'=C\pm \mathbf e_i\), belonging to the molecular sector \(\Mv\pm\mathbf e_j\),
\begin{equation}
\begin{aligned}
&\sum_{C\in C_\Mv}\sum_{i\in j}n_i(C)\hat\rho_{C-\mathbf e_i}
=(N_c-M_j+1)\hat\rho(\Mv-\mathbf e_j),\\\
&\sum_{C\in C_\Mv}\sum_{i\in j}(1-n_i(C))\hat\rho_{C+\mathbf e_i}
=(M_j+1)\hat\rho(\Mv+\mathbf e_j).
\end{aligned}
\label{eq:tw_sum}
\end{equation}
For excitation, \(C'\) contains \(N_c-M_j+1\) ground-state molecules in cell \(j\), each of which can be excited. Conversely, for de-excitation, \(C'\) contains \(M_j+1\) excited molecules, each of which can decay. These multiplicities are independent of \(C'\), allowing the sums to be expressed entirely in terms of the coarse-grained operators \(\hat\rho(\Mv\pm\mathbf e_j)\). Collecting all contributions, we obtain the closed coarse-grained equation
\begin{equation}
\begin{aligned}
\partial_t\hat\rho(\Mv)={}&\textstyle\sum_j\Big\{(N_c-M_j+1)\big[\Gamma_{\uparrow}\hat\rho(\Mv-\mathbf e_j)+\hat A_j\hat\rho(\Mv-\mathbf e_j)\hat A_j^\dagger\big]-(N_c-M_j)\big[\Gamma_{\uparrow}\hat\rho(\Mv)+\tfrac12\{\hat A_j^\dagger\hat A_j,\hat\rho(\Mv)\}\big]\Big\}\\
&+\textstyle\sum_j\Big\{(M_j+1)\big[\Gamma_{\downarrow}\hat\rho(\Mv+\mathbf e_j)+{}\hat E_j^\dagger\hat\rho(\Mv+\mathbf e_j)\hat E_j\big]-M_j\big[\Gamma_{\downarrow}\hat\rho(\Mv)+{}\tfrac12\{\hat E_j\hat E_j^\dagger,\hat\rho(\Mv)\}\big]\Big\}+\Lc_{\mathrm{ph}}\hat\rho(\Mv).
\end{aligned}
\label{eq:tw_hybrid}
\end{equation}
We now represent each \(\hat\rho(\Mv)\), the unnormalised multimode photon density operator of a molecular sector, by its Wigner function \(W(\boldsymbol\alpha,\boldsymbol\alpha^*,\Mv)\), normalised such that \(\sum_{\Mv}\int W=1\). Introducing \(\partial_{\kk}\equiv\partial/\partial\alpha_{\kk}\) and \(\partial^*_{\kk}\equiv\partial/\partial\alpha^*_{\kk}\), the standard Wigner--Weyl correspondences can be introduced through Bopp operators
\begin{equation}
\begin{aligned}
\hat a_{\kk}\hat\rho\mapsto(\alpha_{\kk}+\tfrac12\partial^*_{\kk})W,
\quad
\hat a^\dagger_{\kk}\hat\rho\mapsto(\alpha^*_{\kk}-\tfrac12\partial_{\kk})W,\quad \hat\rho \hat a_{\kk}\mapsto(\alpha_{\kk}-\tfrac12\partial^*_{\kk})W,\quad
\hat\rho\hat a^\dagger_{\kk}\mapsto(\alpha^*_{\kk}+\tfrac12\partial_{\kk})W.
\end{aligned}
\end{equation}
For compactness, we define \(c_{j\kk}=u_{\kk}(\xx_j)\sqrt{\Gamma(\delta_{\kk})}\) and \(e_{j\kk}=u_{\kk}(\xx_j)\sqrt{\Gamma(-\delta_{\kk})}\) for the filtered fields \(A_j=\sum_{\kk}c_{j\kk}\alpha_{\kk}\) and \(E_j=\sum_{\kk}e_{j\kk}\alpha_{\kk}\), and the corresponding Wirtinger derivatives \(\Da_j=\sum_{\kk}c^*_{j\kk}\partial_{\alpha_{\kk}}\) and \(\De_j=\sum_{\kk}e^*_{j\kk}\partial_{\alpha_{\kk}}\), with \((\Da_j)^*=\sum_{\kk}c_{j\kk}\partial_{\alpha^*_{\kk}}\). Their contractions give \(\Da_jA_j=\sum_{\kk}|c_{j\kk}|^2=A^{-1}\sum_{\kk\in\Lambda}\Gamma(\delta_{\kk})\equiv\bar\Gamma^{\mathrm a}\) and \(\De_jE_j\equiv\bar\Gamma^{\mathrm e}\). We apply the Wigner--Weyl map to the four operator products of Eq.~\eqref{eq:tw_hybrid} and reorder the derivatives which gives rise to half-quantum corrections from symmetric ordering \(A_j\Da_jW=\Da_j(A_jW)-\bar\Gamma^{\mathrm a}W\). We group the terms as \(\mathcal J_{j}\) for the jump contributions, and \(\mathcal K_{j}\) for the anticommutators, giving
\begin{equation}
\begin{aligned}
\mathcal J^{\mathrm a}_jW&\equiv\mathcal W\big[\hat A_j\hat\rho\hat A_j^\dagger\big]=\big(|A_j|^2-\tfrac12\bar\Gamma^{\mathrm a}\big)W+\tfrac12\big[\Da_j(A_jW)+\mathrm{c.c.}\big]+\tfrac14\Da_j(\Da_j)^*W,\\
\mathcal K^{\mathrm a}_jW&\equiv\tfrac12\mathcal W\big[\{\hat A_j^\dagger\hat A_j,\hat\rho\}\big]=\big(|A_j|^2-\tfrac12\bar\Gamma^{\mathrm a}\big)W-\tfrac14\Da_j(\Da_j)^*W,\\
\mathcal J^{\mathrm e}_jW&\equiv\mathcal W\big[\hat E_j^\dagger\hat\rho\hat E_j\big]=\big(|E_j|^2+\tfrac12\bar\Gamma^{\mathrm e}\big)W-\tfrac12\big[\De_j(E_jW)+\mathrm{c.c.}\big]+\tfrac14\De_j(\De_j)^*W,\\
\mathcal K^{\mathrm e}_jW&\equiv\tfrac12\mathcal W\big[\{\hat E_j\hat E_j^\dagger,\hat\rho\}\big]=\big(|E_j|^2+\tfrac12\bar\Gamma^{\mathrm e}\big)W-\tfrac14\De_j(\De_j)^*W.
\end{aligned}
\label{eq:tw_JK}
\end{equation}
Likewise mapping the free evolution and the cavity loss gives the full dynamics of the Wigner function
\begin{equation}
\begin{aligned}
\partial_tW(\Mv)={}&\textstyle\sum_{\kk}\Big\{\partial_{\kk}\big[(i\delta_{\kk}+\tfrac{\gamma}{2})\alpha_{\kk}W(\Mv)\big]+\mathrm{c.c.}+\tfrac{\gamma}{2}\partial_{\kk}\partial^*_{\kk}W(\Mv)\Big\}\\
&+\textstyle\sum_j\Big\{(N_c-M_j+1)\big(\Gamma_{\uparrow}+\mathcal J^{\mathrm a}_j\big)W(\Mv-\mathbf e_j)-(N_c-M_j)\big(\Gamma_{\uparrow}+\mathcal K^{\mathrm a}_j\big)W(\Mv)\Big\}\\
&+\textstyle\sum_j\Big\{(M_j+1)\big(\Gamma_{\downarrow}+{}\mathcal J^{\mathrm e}_j\big)W(\Mv+\mathbf e_j)-M_j\big(\Gamma_{\downarrow}+{}\mathcal K^{\mathrm e}_j\big)W(\Mv)\Big\}.
\end{aligned}
\label{eq:tw_wigner}
\end{equation}
Eq.~\eqref{eq:tw_wigner} has a structure in which pumping and absorption lead to \(M_j\to M_j+1\), while emission and decay lead to \(M_j\to M_j-1\). To make this explicit, we define the excitation and de-excitation fluxes \(\Phi^{\mathrm a}_j(\Mv)\equiv(N_c-M_j)(\Gamma_{\uparrow}+\mathcal J^{\mathrm a}_j)W(\Mv)\) and \(\Phi^{\mathrm e}_j(\Mv)\equiv M_j(\Gamma_{\downarrow}+{}\mathcal J^{\mathrm e}_j)W(\Mv)\). Adding and subtracting the fluxes at \(\Mv\), we obtain
\begin{equation}
\begin{aligned}
\partial_tW(\Mv)={}&\mathcal L_{\mathrm{ph}}^W W(\Mv)
+\sum_j\Big[
\Phi_j^{\mathrm a}(\Mv-\mathbf e_j)-\Phi_j^{\mathrm a}(\Mv)
+\Phi_j^{\mathrm e}(\Mv+\mathbf e_j)-\Phi_j^{\mathrm e}(\Mv)
\Big]\\&+\sum_j\Big[
(N_c-M_j)(\mathcal J_j^{\mathrm a}-\mathcal K_j^{\mathrm a})
+M_j(\mathcal J_j^{\mathrm e}-\mathcal K_j^{\mathrm e})
\Big]W(\Mv),
\end{aligned}
\end{equation}
where \(\mathcal L_{\mathrm{ph}}^W\) denotes the Wigner representation of the photon-only Liouvillian. We approximate the discrete jump process by a diffusion process using a second-order Kramers--Moyal expansion. Defining the excited fraction \(f_j=M_j/N_c\), neighbouring molecular sectors are separated by \(h=1/N_c\). Shifts between sectors are translation operators generated by \(\partial_{f_j}\), and the absorption and emission terms read
\begin{equation}
\begin{aligned}
&\big(e^{-h\partial_{f_j}}-1\big)\big[N_c(1-f_j)\big(\Gamma_{\uparrow}+\mathcal J^{\mathrm a}_j\big)W\big]+N_c(1-f_j)\big(\mathcal J^{\mathrm a}_j-\mathcal K^{\mathrm a}_j\big)W,
\\
&\big(e^{h\partial_{f_j}}-1\big)\big[N_cf_j\big(\Gamma_{\downarrow}+{}\mathcal J^{\mathrm e}_j\big)W\big]+N_cf_j\big(\mathcal J^{\mathrm e}_j-\mathcal K^{\mathrm e}_j\big)W.
\end{aligned}
\label{eq:tw_steps}
\end{equation}
Expanding \(e^{\mp h\partial}-1=\mp h\partial+\tfrac12h^2\partial^2\mp\dots\) in \(1/N_c\) and truncating at second order, we arrive at the diffusion approximation
\begin{equation}
\begin{aligned}
\partial_tW={}&\mathcal L^W_{\mathrm{ph}}W+\textstyle\sum_jN_c\big\{(1-f_j)\big(\mathcal J^{\mathrm a}_j-\mathcal K^{\mathrm a}_j\big)+f_j\big(\mathcal J^{\mathrm e}_j-\mathcal K^{\mathrm e}_j\big)\big\}W\\
&-\textstyle\sum_j\partial_{f_j}\big[(1-f_j)\big(\Gamma_{\uparrow}+\mathcal J^{\mathrm a}_j\big)W-f_j\big(\Gamma_{\downarrow}+{}\mathcal J^{\mathrm e}_j\big)W\big]+\tfrac h2\sum_j\partial^2_{f_j}\big[(1-f_j)\big(\Gamma_{\uparrow}+\mathcal J^{\mathrm a}_j\big)W+f_j\big(\Gamma_{\downarrow}+{}\mathcal J^{\mathrm e}_j\big)W\big].
\end{aligned}
\label{eq:tw_km}
\end{equation}
We additionally neglect all phase-space derivatives beyond second order, including mixed terms such as \(\partial_{f_j}\Da_j(\Da_j)^*W\), as required by the truncated Wigner approximation. The resulting second-order evolution has the drift coefficients and diffusion covariances
\begin{equation}
\begin{aligned}
d\alpha_{\kk}&=\Big\{-\big(i\delta_{\kk}+\tfrac{\gamma}{2}\big)\alpha_{\kk}-\tfrac12\textstyle\sum_jN_c\big[(1-f_j)c^*_{j\kk}A_j-f_je^*_{j\kk}E_j\big]\Big\}dt+d\xi_{\kk},\\
df_j&=\Big\{\Gamma_{\uparrow}(1-f_j){}-\Gamma_{\downarrow}f_j+(1-f_j)\big(|A_j|^2-\tfrac12\bar\Gamma^{\mathrm a}\big)-f_j\big(|E_j|^2+\tfrac12\bar\Gamma^{\mathrm e}\big)\Big\}dt+d\eta_j,
\end{aligned}
\label{eq:tw_ito}
\end{equation}
with zero-mean Gaussian noise increments, which in the mixed mode-real space representation satisfy 
\begin{equation}
\begin{aligned}
\mathbb E[d\xi_{\kk}d\xi^*_{\qq}]&=\tfrac12\Big[\gamma\delta_{\kk\qq}+\textstyle\sum_jN_c\big((1-f_j)c^*_{j\kk}c_{j\qq}+f_je^*_{j\kk}e_{j\qq}\big)\Big]dt,\qquad\mathbb E[d\xi_{\kk}d\xi_{\qq}]=0,\\
\mathbb E[d\eta_jd\xi_{\kk}]&=-\tfrac12\big[(1-f_j)c^*_{j\kk}A_j+f_je^*_{j\kk}E_j\big]dt,\\
\mathbb E[d\eta_id\eta_j]&=\frac{\delta_{ij}}{N_c}\Big[\Gamma_{\uparrow}(1-f_j){}+\Gamma_{\downarrow}f_j+(1-f_j)\big(|A_j|^2-\tfrac12\bar\Gamma^{\mathrm a}\big)+f_j\big(|E_j|^2+\tfrac12\bar\Gamma^{\mathrm e}\big)\Big]dt.
\end{aligned}
\label{eq:tw_cov}
\end{equation}
The cross-correlations for the photon and molecular noises arise because absorption and emission change both the photonic field and molecular excitation number. The semiclassical dynamics describe a valid Fokker--Planck equation exactly when its diffusion matrix is positive semidefinite (PSD). For \(0\le f_j\le1\), which needs to be checked throughout the integration, a sufficient and necessary condition for positivity can be found at \(\mathbf{\alpha} =0\), at which point the covariance vanishes. The photon mode noise is positive, and the molecular noise is PSD if and only if \((1-f_j)(\Gamma_\uparrow-\tfrac12\bar\Gamma^{\mathrm a})+f_j(\Gamma_\downarrow+\tfrac12\bar\Gamma^{\mathrm e})\ge0\) in every cell. The only negative contribution is due to spontaneous absorption, and this is compensated by molecular decay \(\Gamma_{\downarrow}\). A mode cutoff of \(100 \, \mathrm{meV}\) helps bound \(\bar\Gamma^{\mathrm a}\) and is used to help satisfy the positivity condition. 

\section{Local mode representation}
\label{sec:A}
To clarify the connection to previous phenomenological models, we show that a leading order expansion of the molecular absorption and emission spectral rates gives real-space equations reminiscent of the phasor model of Gladilin and Wouters in Ref.~\cite{PhysRevA.101.043814}, albeit with a slightly different noise structure. In the mode representation of Eq.~\eqref{eq:tw_ito}, spatial structure in the molecular reservoir couples the photon modes \(\alpha_{\kk}\) and \(\alpha_{\qq}\). To obtain a real-space description, we expand the absorption and emission spectra about the cavity frequency, giving
\begin{equation}
    \Gamma(-\delta_{\kk})\simeq\Gamma^{\mathrm e}_{\omega_c}, \,\quad \Gamma(\delta_{\kk})=e^{\beta\delta_{\kk}}\Gamma(-\delta_{\kk})\simeq\Gamma^{\mathrm a}_{\omega_{c}}(1+\beta K_mk^2).
\end{equation}
The corresponding filtered coefficients are
\begin{equation}
e_{j\kk}=\sqrt{\Gamma^{\mathrm e}_{\omega_c}}u_{\kk}(\xx_j) , \quad  c_{j\kk}=\sqrt{\Gamma^{\mathrm a}_{\omega_c}}(1+\tfrac12\beta K_mk^2)u_{\kk}(\xx_j).
\end{equation}
Defining the lattice field \(\psi_j=\sum_{\kk}u_{\kk}(\xx_j)\alpha_{\kk}\), and identifying \(k^2\mapsto-\nabla^2\) with the spectral Laplacian, then yields
\begin{equation}
\begin{aligned}
A_j=\sqrt{\Gamma^{\mathrm a}_{\omega_c}} \left(\psi_j-\tfrac12\beta K_m\nabla^2\psi_j\right), \quad E_j=\sqrt{\Gamma^{\mathrm e}_{\omega_c}}\psi_j,\quad \bar\Gamma^{\mathrm a} =\Gamma^{\mathrm a}_{\omega_c}\left(d_A^{-1}+\beta K_mC_\Lambda\right), \quad \bar\Gamma^{\mathrm e}=\Gamma^{\mathrm e}_{\omega_c}/d_A,
\end{aligned}
\end{equation}
where \(C_\Lambda=A^{-1}\sum_{\kk\in\Lambda}k^2\). \(K_{ij}\equiv\sum_{\kk}k^2u_{\kk}(\xx_i)u^*_{\kk}(\xx_j)\) generates the spectral Laplacian and derivatives on both the photon field and molecular reservoir. We define the local momentum relaxation term \(\kappa_j=\tfrac{\beta}{2}\Gamma^{\mathrm a}_{\omega_c}M(1-f_j)\), with \(\kappa_0\equiv\tfrac{\beta}{2}\Gamma^{\mathrm a}_{\omega_c}M(1-f_0)\) its value at the saddle point \(f_0\) of Eq.~\eqref{eq:mean-field}. Dropping gradient terms greater than \(O(k^{2})\) gives the local equations of motion
\begin{equation}
\begin{aligned}
d\psi_j={}&\Big\{\big[-i\Delta+iK_m\nabla^2-\tfrac{\gamma}{2}+\tfrac M2\big(\Gamma^{\mathrm e}_{\omega_c}f-\Gamma^{\mathrm a}_{\omega_c}(1-f)\big)\big]\psi+\tfrac{K_m}{2}\big[\kappa\nabla^2\psi+\nabla^2(\kappa\psi)\big]\Big\}_j\,dt+d\xi_j,\\
df_j={}&\Big\{\Gamma_{\uparrow}(1-f){}-\Gamma_{\downarrow}f+\Gamma^{\mathrm a}_{\omega_c}(1-f)|\psi|^2_--\Gamma^{\mathrm e}_{\omega_c}f|\psi|^2_+-\tfrac{\kappa K_m}{M}\big(\psi^*\nabla^2\psi+\psi\nabla^2\psi^*+C_\Lambda\big)\Big\}_j\,dt+d\eta_j,
\end{aligned}
\label{eq:tw_ito_local}
\end{equation}
with \(|\psi|^2_\pm=|\psi|^2\pm(2d_A)^{-1}\) and \(d\xi_j=\sum_{\kk}u_{\kk}(\xx_j)\,d\xi_{\kk}\), whose covariances are
\begin{equation}
\begin{aligned}
\mathbb E[d\xi_id\xi^*_j]&=\Big[\Sigma_\psi\frac{\delta_{ij}}{d_A}+\tfrac12(\kappa_i+\kappa_j)K_m\,K_{ij}\Big]dt,\qquad\mathbb E[d\xi_id\xi_j]=0,\\
\mathbb E[d\eta_id\xi_j]&=-\tfrac12\Gamma_s\psi_j\,\frac{\delta_{ij}}{d_A}\,dt{}-\frac{\kappa_iK_m}{2M}\Big[K_{ij}\psi_i-\frac{\delta_{ij}}{d_A}\nabla^2\psi_i\Big]dt,\\
\mathbb E[d\eta_id\eta_j]&=\frac{\delta_{ij}}{Md_A}\Big\{\Gamma_{\uparrow}(1-f){}+\Gamma_{\downarrow}f+\Gamma^{\mathrm a}_{\omega_c}(1-f)|\psi|^2_-+\Gamma^{\mathrm e}_{\omega_c}f|\psi|^2_+-\tfrac{\kappa K_m}{M}\big(\psi^*\nabla^2\psi+\psi\nabla^2\psi^*+C_\Lambda\big)\Big\}_j\,dt,
\end{aligned}
\label{eq:tw_cov_local}
\end{equation}
where \(\Sigma_\psi=\tfrac12(\gamma+M\Gamma_s)\) and \(\Gamma_s=\Gamma^{\mathrm e}_{\omega_c}f+\Gamma^{\mathrm a}_{\omega_c}(1-f)\) are evaluated at \(\xx_j\). When comparing to Ref.~\cite{PhysRevA.101.043814}, we notice that the equations have similar structure upon \(\kappa_{j}\mapsto \kappa_{0}\), but with additional regularisation terms from Wigner ordering. Unlike Ref.~\cite{PhysRevA.101.043814}, we include \(\Gamma_{\downarrow}\), although the universal behaviour is robust in any case. The uniform rotation \(-i\Delta\psi\) can be gauged out by a transformation \(\psi\to\psi e^{i\Delta t}\). The equations satisfy a continuity-like equation 
\begin{equation}
\begin{aligned}
d\left(\rho + M f\right)_{j}
={}&
\Bigg[
M\Gamma_{\uparrow}(1-f)
{}-M\Gamma_{\downarrow}f
-\gamma \rho
-\mathbf{\nabla}\cdot \big(\mathbf{j}+\mathbf{j}_\kappa\big)
\Bigg]_{j}dt + dN_j
\end{aligned}
\label{eq:local_excitation_balance}
\end{equation}
where \(dN\) is the residual noise contribution, and the currents are defined
\begin{equation}
    \mathbf{j} = -i K_m\left(\psi^{*} \mathbf{\nabla} \psi - \psi \mathbf{\nabla} \psi^{*}\right),\qquad
    \mathbf{j}_\kappa=-K_m|\psi|^2\nabla\kappa=\tfrac{\beta}{2}\Gamma^{\mathrm a}_{\omega_c}MK_m|\psi|^2\nabla f.
\end{equation}
The current \(\mathbf j_\kappa\) arises from \(\kappa\) mediated exchange and vanishes when the molecular excitation \(f\) is uniform. Exchange conserves the local excitation number apart from transport through \(\mathbf j_\kappa\), while \(dN\) receives contributions only from cavity loss, pumping, decay, and Wigner-half ordering. Taking an ensemble average and summing over all space, denoted by the overline, gives the global excitation conservation equation in expectation
\begin{equation}
    \dfrac{d}{dt} \overline{\langle \rho + M f\rangle} = - \gamma \overline{\langle \rho \rangle} + M \Gamma_{\uparrow}\overline{\langle1-f\rangle}{}-M\Gamma_{\downarrow}\overline{\langle f\rangle}.
\label{eq:gain_balance}
\end{equation}
This restates the steady-state condition at mean field, but is a stronger statement, since the photon and molecular density satisfy, at all orders, the steady state \(\gamma \overline{\langle \rho \rangle}{}+M\Gamma_{\downarrow}\overline{\langle f\rangle} = M \Gamma_{\uparrow}\overline{\langle1-f\rangle}\). 
\begin{figure}[t]
\centering
\includegraphics[width=\textwidth]{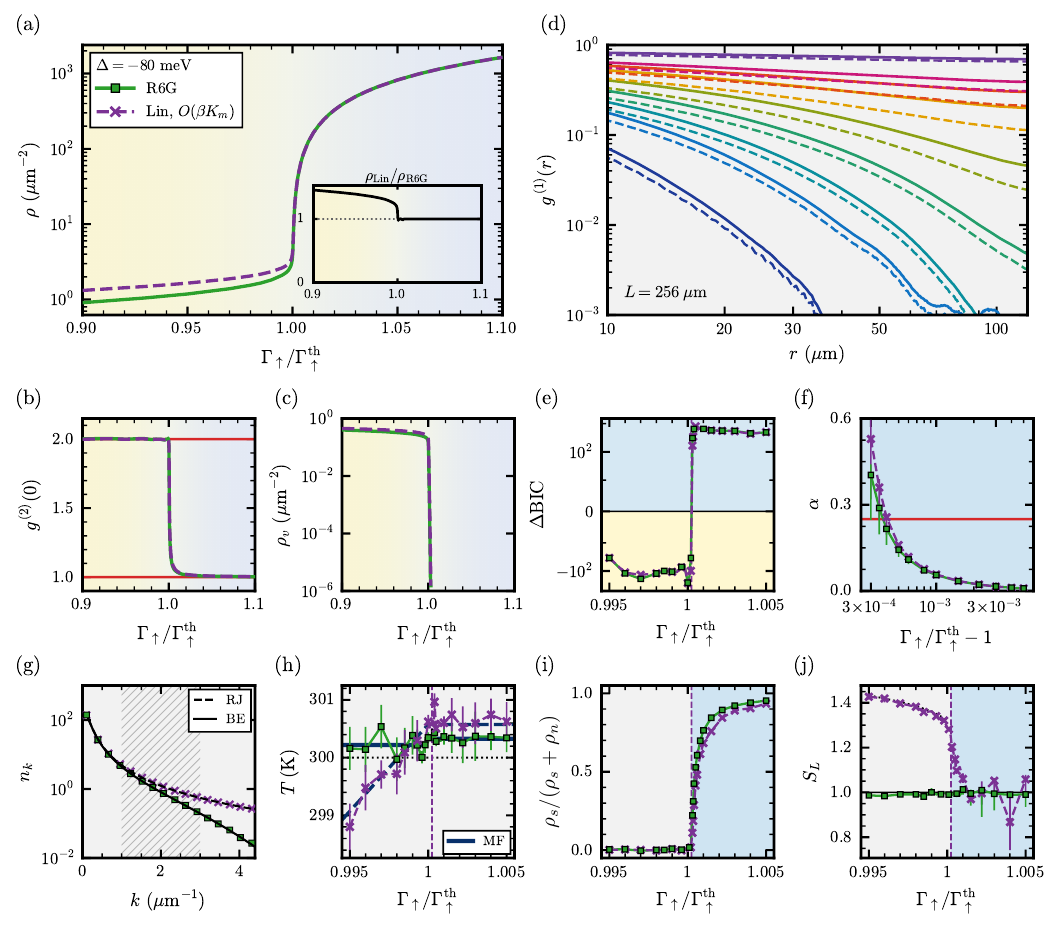}
\caption{{\bf Full Rhodamine 6G (green/solid) rates and the linear approximation (purple/dashed) for \(\Delta = - 80 \, \mathrm{meV}\).} (a)-(c) Observables in Fig.~2 from the main letter. (d)-(f) \(g^{(1)}(r)\) at the same drive strengths \(\Gamma_{\uparrow}\). (g)-(h) \(n_{\mathbf{k}}\) fitted to a Bose--Einstein distribution (black thick) for the R6G data and Rayleigh--Jeans \(k^{-2}\) for the linear theory. (i)-(j) Superfluid observables from the current--current correlators.}
\label{sfig:lin_vs_r6g}
\end{figure}
In Fig.~\ref{sfig:lin_vs_r6g}, we compare the full Rhodamine 6G spectral data in Eq.~\eqref{eq:tw_ito} and the linear approximation in Eq.~\eqref{eq:tw_ito_local} with the same parameters from Fig.~\ref{sfig:tw_lattice}(b). On the whole the results are consistent with both models predicting a BKT-like ordering threshold between short-ranged and algebraic behaviour as detailed in Fig.~\ref{sfig:lin_vs_r6g}(d) showing the spatial \(g^{(1)}(r)\), and its corresponding \(\Delta\mathrm{BIC}\) shown in Fig.~\ref{sfig:lin_vs_r6g}(e). In particular, the average density below threshold is larger than that predicted from Rhodamine 6G data. This is due to the nature of the decay of the one-particle occupations \(n_{\mathbf{k}}\) tail. The linear expansion of the KS relation means that the photons no longer obey Bose--Einstein statistics, and instead satisfy a Rayleigh--Jeans law
\begin{equation}
    n_{\mathbf k}=\frac{M\Gamma^{\mathrm e}_{\omega_c}f}{\gamma-M\big[\Gamma^{\mathrm e}_{\omega_c}f-\Gamma^{\mathrm a}_{\omega_c}(1-f)\big]+2\kappa K_mk^2}=\frac{k_BT_{\mathrm{eff}}}{K_mk^2-\mu},
\label{eq:rayleigh_jeans}
\end{equation}
where \(\mu\) vanishes at threshold, giving the \(k^{-2}\) tail (dashed) in Fig.~\ref{sfig:lin_vs_r6g}(g). An indication of a potential failure of the linear model is shown in Fig.~\ref{sfig:lin_vs_r6g}(j), detailing that the longitudinal-sum rule \( S_L={2K_m\beta\,C_L(k\to0)}/{\rho}\) is violated in the disordered regime. \(C_{L}\) is calculated from the current--current correlator with the Wigner--Weyl corrections. This points to the fact that in order to faithfully describe the dynamics around threshold, it is important to use the full KS relation to retain Bose-Einstein statistics. 

\begin{figure}[p]
\centering
\includegraphics[width=\textwidth,height=0.87\textheight,keepaspectratio]{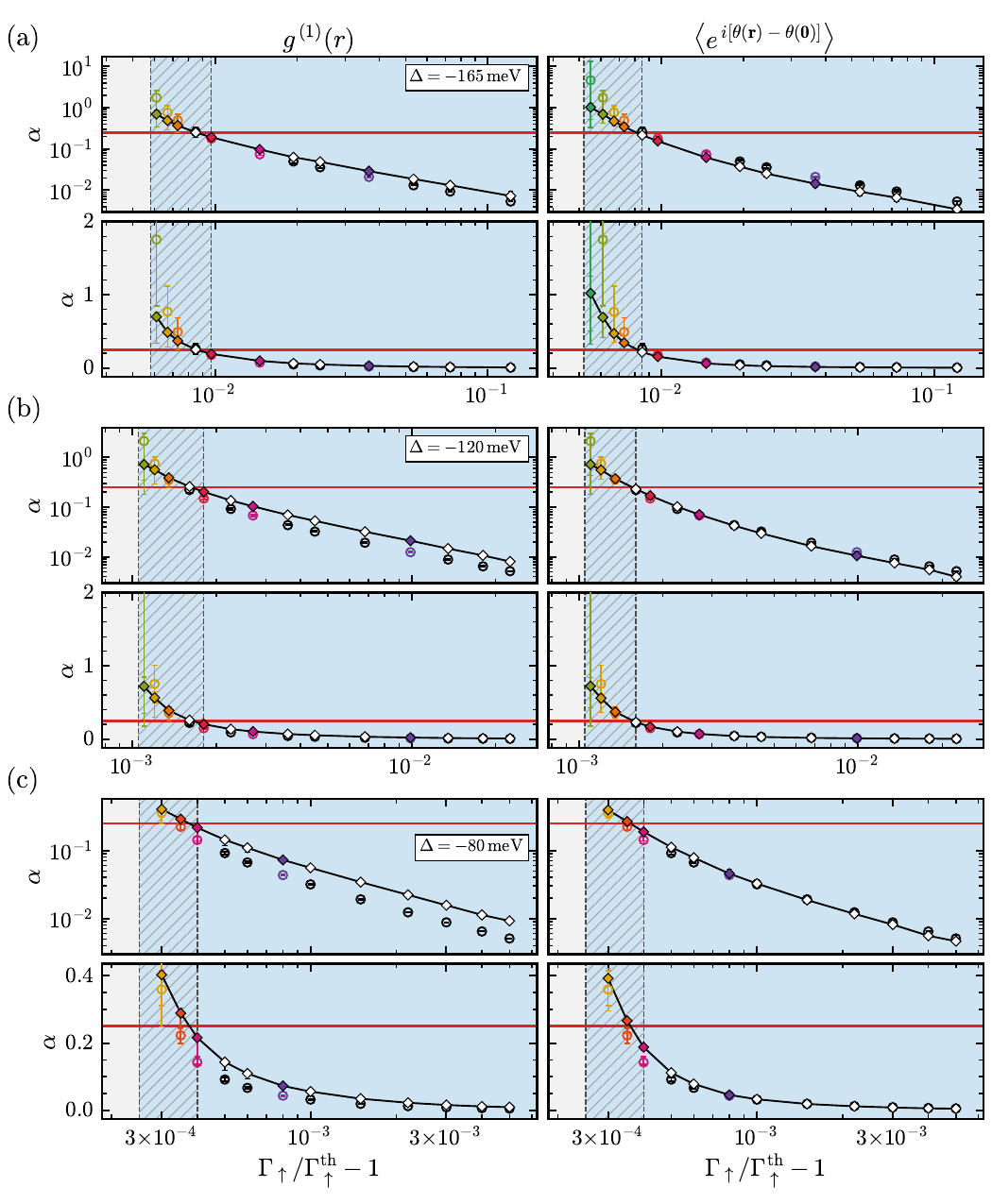}
\caption{{\bf Algebraic exponents from \(g^{(1)}(r)\) and \(\langle e^{i[\theta(\mathbf{r})-\theta(\mathbf{0})]}\rangle\).} Left column: \(g^{(1)}(r)\) gives \(\alpha>\alpha_T\), indicating reduced coherence due to density fluctuations. Right column: the phase correlation function \(\langle e^{i[\theta(\mathbf{r})-\theta(\mathbf{0})]}\rangle\) yields \(\alpha\approx\alpha_T\) at small detunings, while larger red detunings produce a systematic offset. For each detuning, the upper panels use logarithmic scales on both axes to highlight algebraic decay in the ordered regime, while the lower panels use a linear vertical axis and a logarithmic horizontal axis to facilitate comparison near the transition.}
\label{sfig:alpha_exponents}
\end{figure}

\section{Saddle-Point Equations and Gaussian Corrections}\label{sec:B}
The low-energy structure is determined by the global \(\mathrm{U}(1)\) symmetry \(\psi\mapsto e^{i\phi}\psi\). It is therefore sufficient to focus on the low-momentum expansion of the rates around the cavity frequency with the starting point Eq.~\eqref{eq:tw_ito_local}. To expose the phase degree of freedom, we transform from the Wigner field to density and phase variables,
\begin{equation}
(\psi,\psi^*,f)\mapsto(\rho_W,\theta,f),
\qquad
\rho_W=|\psi|^2,
\qquad
\theta=\arg\psi .
\end{equation}
The transformation is well-defined for \(\psi\neq0\), thus in the absence of defects. It is convenient to write the Laplacian acting on the field \( {\nabla^2\psi}/{\psi}=\mathcal A(\rho_W,\theta)
+i\mathcal B(\rho_W,\theta)\), using the decomposition \(\mathcal A
=
{(\nabla^2\sqrt{\rho_W}})/{\sqrt{\rho_W}}
-(\nabla\theta)^2\) and \(\mathcal B
=
\nabla^2\theta
+\nabla\log(\rho_W)\cdot\nabla\theta\).
The density--phase It\^o equations take the compact form 
\begin{equation}
\begin{aligned}
    d\rho_W
    &= \left[G(f)\rho_W
    +2K_m\rho_W(\kappa\mathcal A-\mathcal B)
    {}+K_m\nabla\cdot(\rho_W\nabla\kappa)
    +\frac{\Sigma_\psi}{d_A}
    +\kappa K_m C_\Lambda\right]dt {}+d\Xi_\rho,
    \\[1ex]
    d\theta
    &=K_m(\mathcal A+\kappa\mathcal B{}+\nabla\kappa\cdot\nabla\theta)\,dt
    {}+d\Xi_\theta,
    \\[1ex]
    df
    &=\left[\Gamma_{\omega_c}^{\mathrm a}(1-f)\rho
    -\Gamma_{\omega_c}^{\mathrm e}f\rho_+
    +\Gamma_{\uparrow}(1-f)
    {}-\Gamma_{\downarrow}f
    -\frac{\kappa K_m}{M}(2\rho_W\mathcal A+C_\Lambda)\right]dt
    {}+d\eta .
\end{aligned}
\end{equation}
where \(\rho_{+}\equiv\rho_W+(2d_A)^{-1}\), and \(\rho\) is the physical density. The terms in \(\nabla \kappa\) come from the symmetrised drift. Strictly the noises are multiplicative \(d\Xi_\rho\equiv\psi^*d\xi+\psi\,d\xi^*\) and \(d\Xi_\theta\equiv\operatorname{Im}(\psi^*d\xi)/\rho_W\). However, for simplicity and since it does not affect the low-energy theory, we set the phase as uniform in the noise, removing the cross-correlation between density and phase noises, while preemptively setting \(\rho_{i}\mapsto \rho_{0}\) and \(f_{i} \mapsto f_{0}\) to their mean field values. The noise covariances become
\begin{equation}
\begin{gathered}
\mathbb E[d\Xi_\rho(\xx_i)d\Xi_\rho(\xx_j)]=2\rho_0\Big(\Sigma_{\psi,0}\frac{\delta_{ij}}{d_A}+\kappa_0K_mK_{ij}\Big)dt,\qquad
\mathbb E[d\Xi_\theta(\xx_i)d\Xi_\theta(\xx_j)]=\frac{1}{2\rho_0}\Big(\Sigma_{\psi,0}\frac{\delta_{ij}}{d_A}+\kappa_0K_mK_{ij}\Big)dt,\\
\mathbb E[d\eta(\xx_i)d\Xi_\rho(\xx_j)]=-\rho_0\Big(\Gamma_{s,0}\frac{\delta_{ij}}{d_A}+\frac{\kappa_0K_m}{M}K_{ij}\Big)dt,\qquad
\mathbb E[d\Xi_\rho(\xx_i)d\Xi_\theta(\xx_j)]=\mathbb E[d\eta(\xx_i)d\Xi_\theta(\xx_j)]=0,\\
\mathbb E[d\eta(\xx_i)d\eta(\xx_j)]=\frac{\delta_{ij}}{Md_A}\Big[\Gamma_{\uparrow}(1-f_0)+\Gamma_{\downarrow}f_0+\Gamma_{s,0}\rho_0\Big]dt.
\end{gathered}
\label{eq:density_phase_cov}
\end{equation}
We define \(\Gamma_{s,0}=\Gamma^{\mathrm e}_{\omega_c}f_0+\Gamma^{\mathrm a}_{\omega_c}(1-f_0)\), while \(\Sigma_{\psi,0}=\tfrac12(\gamma+M\Gamma_{s,0})\). To derive consistent fluctuation equations about the saddle point, we organise the terms according to the following hierarchy:
\begin{gather*}
\mathrm{Deterministic \, MF} \sim \mathcal{O}(\epsilon^{0})\\
    \mathrm{Noise\, terms, Linear \, fluctuations} \sim \mathcal{O}(\epsilon^{1/2})\\
    \mathrm{It\hat{o} \, drifts, \, Gaussian \, corrections} \sim \mathcal{O}(\epsilon)
\end{gather*}
where we aim to find a solution
\begin{equation}
\begin{aligned}
    \rho_W(\mathbf{x},t) &= \rho_{0} + \epsilon^{1/2} \chi(\mathbf{x},t) + \epsilon \rho_{1} + \ldots \\
    f(\mathbf{x},t) &= f_{0} + \epsilon^{1/2} \pi(\mathbf{x},t) + \epsilon f_{1} + \ldots \, . 
\end{aligned}
\label{eq:expansion_full}
\end{equation}
Consistent with this hierarchy, we omit the half-quantum and \(C_\Lambda\) contributions to the molecular noise. Like the It\^o drifts, they are \(O(\epsilon)\) relative to the leading covariance and so only enter the noise at \(O(\epsilon^{3/2})\).
\subsection{Zeroth Order Saddle-Point Equations}
The zeroth order saddle-point equations can be solved to give
\begin{equation}
\renewcommand{\arraystretch}{1.6}
\begin{array}{rcl @{\qquad} | @{\qquad} rcl} \rho_{0}
&=&
\dfrac{
    \Gamma_{\uparrow}
    \left(M\Gamma^{\mathrm e}_{\omega_c}-\gamma\right)
    {}-\Gamma_{\downarrow}\left(M\Gamma^{\mathrm a}_{\omega_c}+\gamma\right)
}{
    \gamma\left(
        \Gamma^{\mathrm e}_{\omega_c}+\Gamma^{\mathrm a}_{\omega_c}
    \right)
}
&
f_{0}
&=&
\dfrac{
    \Gamma^{\mathrm a}_{\omega_c}+\gamma/M
}{
    \Gamma^{\mathrm e}_{\omega_c}+\Gamma^{\mathrm a}_{\omega_c}
}
\\[4pt]
&=&
\dfrac{
    M\big[\Gamma_{\uparrow}
    \left(1-f_{0}\right){}-\Gamma_{\downarrow}f_0\big]
}{
    \gamma
}
&
&=&
\dfrac{
    1+
    ({\gamma}/{M\Gamma^{\mathrm a}_{\omega_c}})
}{
    1+e^{-\beta\Delta}
}
\end{array}
\label{eq:mean-field}
\end{equation}
where we have used the KS relation. A non-trivial saddle point requires that the spontaneous emission into the photon gas exceeds cavity dissipation channels \( M \Gamma^{\mathrm e}_{\omega_{c}} > \gamma\), ensuring \(f_{0}<1\), while additionally the pump exceeds the threshold
\begin{equation}
\Gamma_{\uparrow}>\Gamma_{\uparrow}^{\mathrm{th}}\equiv\frac{\Gamma_{\downarrow}f_0}{1-f_0}=\Gamma_{\downarrow}\frac{M\Gamma^{\mathrm a}_{\omega_c}+\gamma}{M\Gamma^{\mathrm e}_{\omega_c}-\gamma}\simeq\Gamma_{\downarrow}e^{\beta\Delta}.
\label{eq:threshold}
\end{equation}
\section{First Order Gaussian Fluctuations}
\label{sec:C}
\begin{figure}[t]
    \centering
    \includegraphics[width=0.7\textwidth]{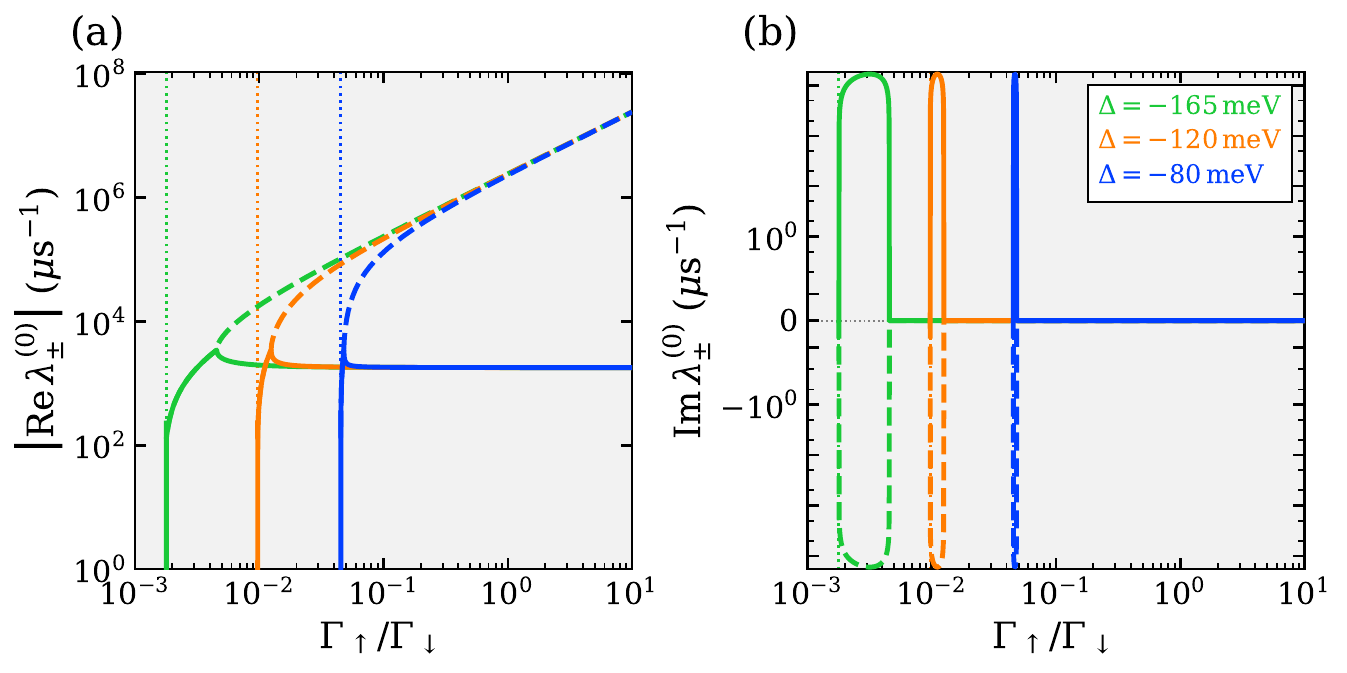}
    \caption{{ \bf Zero-momentum gapped eigenvalues \(\lambda_{\pm}^{(0)}\) from Eq.~\eqref{seq:eigenvalueszero} }. (a) \(\lvert\operatorname{Re}\lambda_{\pm}^{(0)}\rvert\) indicate that gapped sector damping increases with pump strength, with the threshold shown by \(\Gamma_{\uparrow}^{\mathrm{th}}/\Gamma_{\downarrow}=f_0/(1-f_0)\) (dotted). (b) \(\operatorname{Im}\lambda_{\pm}^{(0)}\) exhibit a bifurcation to complex-conjugate pairs. The BKT transition lies within a regime of underdamped, oscillatory relaxation. }
    \label{sfig:zero_eigenvalue}
\end{figure}
Collecting all terms to \(O(\epsilon^{1/2})\) gives the linear stability equations. All It\^o drift terms are dropped. We collect the fluctuation fields into
\begin{equation}
    X(\mathbf{x},t)
    =
    {\left(
        \theta(\mathbf{x},t),
        \chi(\mathbf{x},t),
        \pi(\mathbf{x},t)
    \right)}^T ,
\end{equation}
with \(\langle\chi\rangle=\langle\pi\rangle=0\). The expansion is suitable in the high-density ordered regime, where density and molecular fluctuations remain small. The Gaussian fluctuations can be solved in Fourier space, governed by the Langevin equation
\begin{equation}
    \partial_t X_k
    =
    \hat M_{0}(k)X_k+\Xi_k ,
\end{equation}
where we define the Jacobian matrix
\begin{equation}
\hat M_0(k)=
\vcenter{\hbox{\scalebox{0.92}{\begin{tikzpicture}[x=1cm,y=1cm]

  \node[inner sep=0] (Mzero) {\(
  \begin{paddedpmatrix}

  -\kappa_0 K_m k^2
  &
  -\dfrac{K_m k^2}{2\rho_0}
  &
  0
  \\[1.5ex]

  2K_m\rho_0 k^2
  &
  -\kappa_0 K_m k^2
  &
  M\left(
      \Gamma_{\omega_c}^{\mathrm a}
      +
      \Gamma_{\omega_c}^{\mathrm e}
  \right)\rho_0
  {}+\dfrac{\kappa_0K_m\rho_0k^2}{1-f_0}
  \\[1.5ex]

  0
  &
  \dfrac{\kappa_0 K_m k^2-\gamma}{M}
  &
  -\left[
      \left(
          \Gamma_{\omega_c}^{\mathrm a}
          +
          \Gamma_{\omega_c}^{\mathrm e}
      \right)\rho_0
      +
      \Gamma_{\uparrow}
      {}+\Gamma_{\downarrow}
  \right]

  \end{paddedpmatrix}
  \)};

  \begin{scope}[on background layer]

    \coordinate (SW) at ($(Mzero.south west)+(0.30cm,0.08cm)$);
    \coordinate (SE) at ($(Mzero.south east)+(-0.30cm,0.08cm)$);
    \coordinate (NW) at ($(Mzero.north west)+(0.30cm,-0.08cm)$);
    \coordinate (NE) at ($(Mzero.north east)+(-0.30cm,-0.08cm)$);

    \coordinate (XS) at ($(SW)!0.34!(SE)$);
    \coordinate (YS) at ($(SW)!0.66!(NW)$);
    \coordinate (C)  at (XS |- YS);

    \fill[red!12,fill opacity=0.15]
        ($(C)+(-0.04cm,0.04cm)$) rectangle (NW);
    \draw[red,thick,rounded corners]
        ($(C)+(-0.04cm,0.04cm)$) rectangle (NW);

    \fill[teal!12,fill opacity=0.15]
        ($(C)+(0.04cm,0.04cm)$) rectangle (NE);
    \draw[teal!60!black,thick,rounded corners]
        ($(C)+(0.04cm,0.04cm)$) rectangle (NE);

    \fill[orange!12,fill opacity=0.15]
        (SW) rectangle ($(C)+(-0.04cm,-0.04cm)$);
    \draw[orange!80!black,thick,rounded corners]
        (SW) rectangle ($(C)+(-0.04cm,-0.04cm)$);

    \fill[blue!12,fill opacity=0.15]
        ($(C)+(0.04cm,-0.04cm)$) rectangle (SE);
    \draw[blue,thick,rounded corners]
        ($(C)+(0.04cm,-0.04cm)$) rectangle (SE);

  \end{scope}

\end{tikzpicture}}}}
\label{eq:M0_highlighted}
\end{equation}
and the coloured noise \(\Xi_{k}\) with covariance \(\mathbb{E}[\Xi_{\mathbf{k}}(t) \Xi_{\mathbf{q}}(t')] = \hat{Q}_{0}(k) \delta_{\mathbf{k},-\mathbf{q}} \delta(t-t')\) 
\begin{equation}
\hat Q_0(k)=
\vcenter{\hbox{\scalebox{0.82}{\begin{tikzpicture}[x=1cm,y=1cm]

  \node[inner sep=0] (Qzero) {\(
  \begin{paddedpmatrix}

  \dfrac{
      \Sigma_{\psi,0}
      +
      \kappa_0 K_m k^2
  }{2\rho_0}
  &
  0
  &
  0
  \\[1.5ex]

  0
  &
  2\rho_0
  \left(
      \Sigma_{\psi,0}
      +
      \kappa_0 K_m k^2
  \right)
  &
  -\rho_0
  \left(
      \Gamma_{s,0}
      +
      \dfrac{\kappa_0 K_m k^2}{M}
  \right)
  \\[1.5ex]

  0
  &
  -\rho_0
  \left(
      \Gamma_{s,0}
      +
      \dfrac{\kappa_0 K_m k^2}{M}
  \right)
  &
  \dfrac{
      \Gamma_{\uparrow}(1-f_0)
      +\Gamma_{\downarrow}f_0
      +\Gamma_{s,0}\rho_0
  }{M}

  \end{paddedpmatrix}
  \)};

  \begin{scope}[on background layer]

    \coordinate (SW) at ($(Qzero.south west)+(0.30cm,0.08cm)$);
    \coordinate (SE) at ($(Qzero.south east)+(-0.30cm,0.08cm)$);
    \coordinate (NW) at ($(Qzero.north west)+(0.30cm,-0.08cm)$);
    \coordinate (NE) at ($(Qzero.north east)+(-0.30cm,-0.08cm)$);

    \coordinate (XS) at ($(SW)!0.34!(SE)$);
    \coordinate (YS) at ($(SW)!0.66!(NW)$);
    \coordinate (C)  at (XS |- YS);

    \fill[red!12,fill opacity=0.15]
        ($(C)+(-0.04cm,0.04cm)$) rectangle (NW);
    \draw[red,thick,rounded corners]
        ($(C)+(-0.04cm,0.04cm)$) rectangle (NW);

    \fill[teal!12,fill opacity=0.15]
        ($(C)+(0.04cm,0.04cm)$) rectangle (NE);
    \draw[teal!60!black,thick,rounded corners]
        ($(C)+(0.04cm,0.04cm)$) rectangle (NE);

    \fill[orange!12,fill opacity=0.15]
        (SW) rectangle ($(C)+(-0.04cm,-0.04cm)$);
    \draw[orange!80!black,thick,rounded corners]
        (SW) rectangle ($(C)+(-0.04cm,-0.04cm)$);

    \fill[blue!12,fill opacity=0.15]
        ($(C)+(0.04cm,-0.04cm)$) rectangle (SE);
    \draw[blue,thick,rounded corners]
        ($(C)+(0.04cm,-0.04cm)$) rectangle (SE);

  \end{scope}

\end{tikzpicture}.
}}}
\label{eq:Q0_highlighted}
\end{equation}
For perturbations evolving as \(e^{\lambda_i(k)t}\), stability requires that all non-hydrodynamic modes have \(\operatorname{Re}\lambda_i(k)<0\),
while the phase sector contains a symmetry-protected Goldstone mode. In the zero momentum sector, the Jacobian is block diagonal \(\hat M_{\mathrm c}\oplus\hat M_{\mathrm g}\).
\begin{figure}[t]
\centering
\includegraphics[width=0.7\textwidth]
{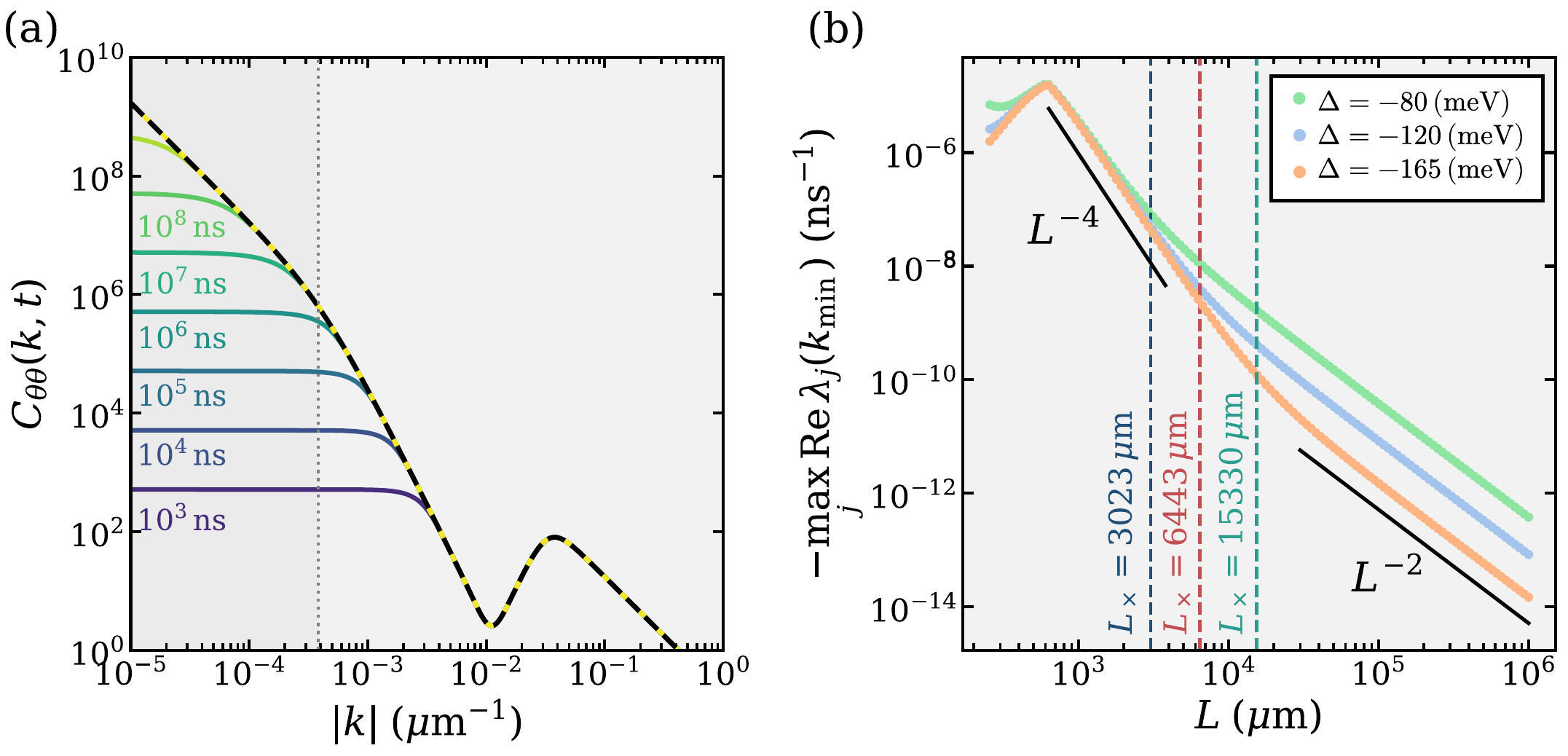}
\caption{
{\bf{ Gaussian relaxation of the phase fluctuations.}}
(a) Time evolution of
\(\langle|\theta(\mathbf{k},t)|^2\rangle\) towards its stationary
value. The smallest momenta relax most slowly as the system size is
increased.
(b) Finite-size scaling of the spectral gap of
\(\hat M_0(k_{\min})\), with \(k_{\min}=2\pi/L\), showing the crossover
from an intermediate \(L^{-4}\) regime to asymptotic diffusive
\(L^{-2}\) relaxation for nonzero \(\kappa\).
}
\label{sfig:covariancetime}
\end{figure}
The critical block vanishes, whereas the second \(2\times 2\) block corresponds to the gapped density--molecular dynamics with eigenvalues
\begin{equation}
\lambda_{\pm}^{(0)} = -\frac{\Gamma_r}{2} \pm \left( \frac{\Gamma_r^2}{4} - \Omega_0^2 \right)^{1/2},
\label{seq:eigenvalueszero}
\end{equation}
where we define
\begin{equation}
\Gamma_{r} = \left( \Gamma_{\omega_c}^{\mathrm a} + \Gamma_{\omega_c}^{\mathrm e} \right)\rho_0 + \Gamma_{\uparrow}{}+\Gamma_{\downarrow}\,, \quad
\Omega_0^2 = \gamma \left( \Gamma_{\omega_c}^{\mathrm a} + \Gamma_{\omega_c}^{\mathrm e} \right)\rho_0 .  
\end{equation}
Linear stability of the saddle point requires that \(\Gamma_{r}>0\) and \(\Omega_{0}^2>0\) which simply restates the threshold condition for \(\rho_0>0\). It is an underdamped complex-conjugate pair when \(
4\Omega_0^2>\Gamma_r^2\) with frequency \(\omega_0 = \left( \Omega_0^2-{\Gamma_r^2}/{4} \right)^{1/2}\). The linear spectrum does not itself determine a BKT transition, but establishes the relaxation structure about the saddle point and the separation of timescales between gapped density--reservoir sector and hydrodynamic phase mode. Expanding the Goldstone eigenvalue of \(\hat M_0(k)\) about \(k=0\) gives
\begin{equation}
\lambda_G(k)
=
-\kappa_0 K_m k^2
-
\frac{K_m^2\Gamma_r}{\Omega_0^2}k^4
+
\mathcal O(k^6).
\label{eq:goldstone_smallk}
\end{equation}
At \(k_{\min}=2\pi/L\), the \(k^4\) contribution may dominate over an intermediate range of system
sizes, whereas any nonzero \(\kappa_0\), arising from momentum-dependent
molecular--photon exchange, ultimately produces diffusive \(L^{-2}\)
relaxation. We now consider how this spectrum controls the convergence of the fluctuations to their stationary state. For the Gaussian covariance, \(\hat C(k,t)=\left\langle
X_{\mathbf{k}}(t)X_{-\mathbf{k}}^{T}(t)\right\rangle \), the Ornstein--Uhlenbeck dynamics generated by \(\hat M_0(k)\) and
\(\hat Q_0(k)\) give a time-dependent Lyapunov equation
\begin{figure}[t]
\centering
\includegraphics[width=0.85\textwidth]
{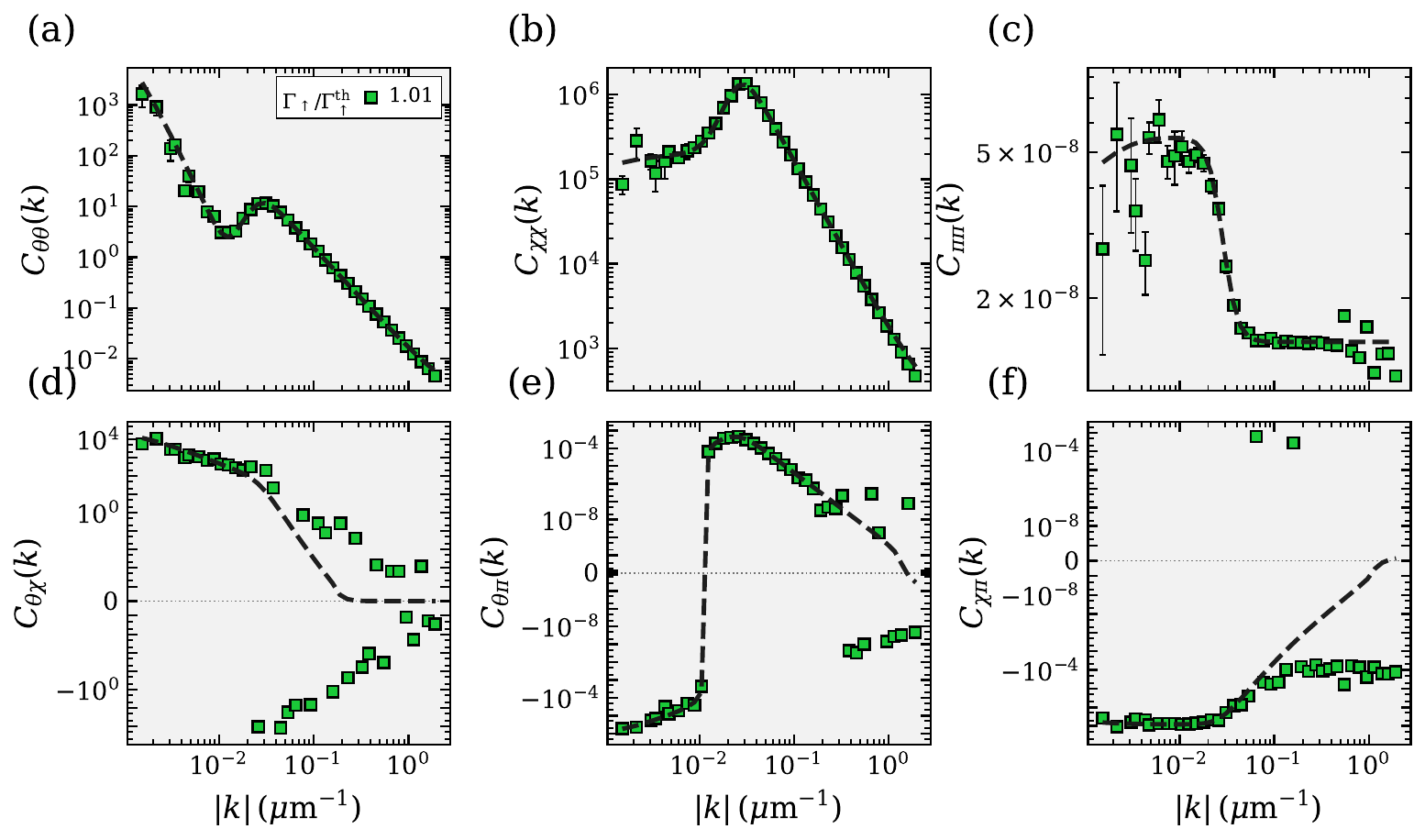}
\caption{
{\bf {Two-point fluctuation correlators.}} Gaussian theory of Eq.~\eqref{eq:M0_highlighted} for detuning \(\Delta=-80\,\mathrm{meV}\) and \(L=4096\, \mu\mathrm{m}\). Momentum-space covariance components obtained from the full stochastic simulations (markers) and the linearised Gaussian theory from the Lyapunov equation in Eq.~\eqref{eq:lyapunovspectral} (dashed). 
}
\label{sfig:covariance}
\end{figure}
\begin{equation}
\partial_t\hat C(k,t)
=
\hat M_0(k)\hat C(k,t)
+
\hat C(k,t)\hat M_0^{T}(k)
+
\hat Q_0(k).
\label{eq:timedependentlyapunov}
\end{equation}
For stable nonzero-momentum modes, the initial-condition decays and the covariance approaches a stationary value. The convergence is controlled by sums of eigenvalues, \(\lambda_i(k)+\lambda_j(k)\), so that the slowest phase covariance relaxes on the scale \(\tau_C(k_{\min}) \sim \left[-2\,\operatorname{Re}\lambda_G(k_{\min})\right]^{-1}\) shown in Fig.~\ref{sfig:covariancetime} for the phase correlator. In the long-time limit, \(\partial_t\hat C(k,t)=0\), and the stationary equal-time covariance can be expressed in terms of biorthogonal right and left eigenvectors of \(\hat M_0(k)\). This is in general diagonalisable, but non-normal. The right and left eigenvectors
\(r_i(k)\) and \(\ell_i(k)\), satisfy
\begin{equation}
    \hat M_0(k)r_i(k)=\lambda_i(k)r_i(k),
    \qquad
    \ell_i^{T}(k)\hat M_0(k)=\lambda_i(k)\ell_i^{T}(k),
    \qquad
    \ell_i^{T}(k)r_j(k)=\delta_{ij},
\end{equation}
giving the spectral decomposition of the stationary covariance
\begin{equation}
\hat C(k)
=
-
\sum_{i,j=1}^{3}
\frac{
\ell_i^{T}(k)\hat Q_0(k)\ell_j(k)
}{
\lambda_i(k)+\lambda_j(k)
}
r_i(k)r_j^{T}(k),
\qquad
k\neq0.
\label{eq:lyapunovspectral}
\end{equation}
We compare the Gaussian predictions with the full stochastic dynamics in Fig.~\ref{sfig:covariance}. Away from the ordering transition, the Gaussian theory reproduces the fluctuation covariances at small momenta. At larger momenta, the linear approximation to \(\Gamma(\delta_{\kk})\) introduces deviations from the full stochastic results. These covariances also reveal the breaking of time-reversal symmetry in the stationary state. Under time reversal, \(T:\psi\mapsto\psi^*\), such that \(T:\theta\mapsto-\theta\) while  \(T:\chi\mapsto\chi\). Invariance of the stationary distribution under this transformation would therefore imply \(C_{\theta\chi}(k) = \left\langle \theta_{\mathbf{k}}\chi_{-\mathbf{k}} \right\rangle = 0\). The finite density--phase covariance observed in Fig.~\ref{sfig:covariance}(d) provides a direct signature of broken time-reversal symmetry and of the non-equilibrium character of the stationary state~\cite{PhysRevA.104.043516}.

\section{Mapping to the nKSE}\label{sec:D}

Returning to the Jacobian in Eq.~\eqref{eq:M0_highlighted}, we observe that phase and gapped fluctuations only couple at \(\mathcal{O}(k^2)\). We proceed by integrating out the gapped density--reservoir sector using a centre-manifold reduction. We solve the eigenvalue and eigenvectors of \(\hat M_{0}(k)\) as analytic functions of momentum,
\begin{equation}
\begin{aligned}
    \lambda_G(k)
    &=
    \lambda^{(0)}
    +
    k^2\lambda^{(2)}
    +
    k^4\lambda^{(4)}
    +
    \mathcal{O}(k^6),
    \\
    \ell^{T}(k)
    &=
    \ell_0^{T}
    +
    k^2\ell_2^{T}
    +
    \mathcal{O}(k^4),
    \\
    r(k)
    &=
    r_0
    +
    k^2r_2
    +
    \mathcal{O}(k^4).
\end{aligned}
\label{eq:centreExpansion}
\end{equation}
The component index has been suppressed, as it is understood that we are projecting onto the gapless sector. We decompose the Jacobian as \(\hat M_0(k)=\hat M^{(0)}+k^2\hat M^{(2)}\). At zero momentum, the critical eigenvalue is \(\lambda^{(0)}=0\) and the left and right eigenvectors coincide \(r_{0} = \ell_{0} = \hat{e}_{1}\), satisfying the biorthogonal normalisation \(\ell_0^Tr_0=1\). The projector onto the critical phase direction is \(P_{\mathrm c}=r_0\ell_0^T\), with complementary projector \(P_{\mathrm g}=\mathbb I-P_{\mathrm c}\) onto the gapped density--molecular sector. In powers of \(k^2\), the right- and left-eigenvector equations are
\begin{equation}
\begin{aligned}
    \hat M^{(0)}r_2+\hat M^{(2)}r_0
    &=
    \lambda_2r_0,
    \\
    \ell_2^{T}\hat M^{(0)}+\ell_0^{T}\hat M^{(2)}
    &=
    \lambda_2\ell_0^T,
    \\
    \hat M^{(0)}r_4+\hat M^{(2)}r_2
    &=
    \lambda_2r_2+\lambda_4r_0,
    \\
    \ell_4^{T}\hat M^{(0)}+\ell_2^{T}\hat M^{(2)}
    &=
    \lambda_2\ell_2^T+\lambda_4\ell_0^T.
\end{aligned}
\end{equation}
The eigenvectors are defined up to additions proportional to the
critical mode, and we fix this freedom by imposing
\(\ell_i^{T}r_0=\ell_0^{T}r_i=0\) for \(i\neq0\). Since
\(\hat M^{(0)}\) is singular, we introduce the reduced inverse on the
gapped subspace,
\begin{equation}
\hat R_0^{-1}
=
P_{\mathrm g}
\left(
0\oplus\hat M_{\mathrm g}^{-1}
\right)
P_{\mathrm g},
\end{equation}
where
\(\hat M_{\mathrm g}\) denotes the lower
\(2\times2\) block of \(\hat M^{(0)}\). The momentum corrections then
take the same form as in non-Hermitian perturbation theory,
\begin{equation}
\begin{aligned}
    \lambda_2
    &=
    \ell_0^{T}\hat M^{(2)}r_0,
    \lambda_4
    =
    \ell_0^{T}\hat M^{(2)}r_2,
    \\
    r_2
    &=
    -\hat R_0^{-1}P_{\mathrm g}
    \left(
        \hat M^{(2)}-\lambda_2\mathbb{I}
    \right)r_0,
    \\
    \ell_2^T
    &=
    -\ell_0^T
    \left(
        \hat M^{(2)}-\lambda_2\mathbb{I}
    \right)
    P_{\mathrm g}\hat R_0^{-1}.
\end{aligned}
\label{eq:centerPerturbation}
\end{equation}
The momentum expansion of the gapless eigenvalue is precisely Eq.~\eqref{eq:goldstone_smallk}. We left-multiply the fluctuation expansion by \(\ell^{T}(k) = \ell_{0}^{T} + k^2 \ell_{2}^{T} + \mathcal{O}(k^4)\), defining \(\tilde{\theta}_{k} = \ell^T X_{k}\) where \(X_k\) is the vector of fluctuations. We ignore \(r_{4}\) and \(\ell_{4}^{T}\) corrections since these contribute beyond the order required. The density and molecular fluctuations become pinned to the phase according to
\begin{equation}
\begin{aligned}
\chi_{\mathbf k}
&=
\frac{
2K_m\left[\left(\Gamma_{\omega_c}^{\mathrm a}+\Gamma_{\omega_c}^{\mathrm e}\right)\rho_0+\Gamma_{\uparrow}+\Gamma_{\downarrow}\right]
}{
\gamma
\left(
\Gamma_{\omega_c}^{\mathrm a}
+
\Gamma_{\omega_c}^{\mathrm e}
\right)
}
k^2\widetilde{\theta}_k
+
\mathcal O(k^4)\,,
\quad
\pi_\mathbf{k}
=
-
\frac{
2K_m
}{
M\left(
\Gamma_{\omega_c}^{\mathrm a}
+
\Gamma_{\omega_c}^{\mathrm e}
\right)
}
k^2\widetilde{\theta}_{\mathbf k}
+
\mathcal O(k^4).
\end{aligned}
\end{equation}
The dynamical system can be expressed in its linear eigenbasis as
\begin{equation}
\begin{aligned}
    \partial_t\widetilde{\theta}_k
    &=
    \left(
        \lambda^{(2)}k^2
        +
        \lambda^{(4)}k^4
    \right)
    \widetilde{\theta}_k
    +
    \frac{1}{2}
    \int_q
    \left(
        \sum_{ijk}
        {(\ell^T)}_i
        r_{j}r_k
        \hat H^i_{jk}
    \right)
    \widetilde{\theta}_q
    \widetilde{\theta}_{k-q}
    +
    \ell^T\Xi\,,
\end{aligned}
\end{equation}
We have also included the second-order terms arising from the Hessian expansion. From momentum counting, it is sufficient to retain \(r(k)=r_0\) at zeroth order. Since both \(r_0\) and \(\ell_0\) coincide
exactly with the phase basis vector, the projection selects the \((1,1)\) phase component. The only Hessian component contributing at \(\mathcal O(k^2)\) is \(\hat H{(k,q)}^1_{11}=
        2K_m\,\mathbf{q}\!\cdot\!(\mathbf{k}-\mathbf{q})\).
Likewise, the effective noise covariance is obtained by projecting the Gaussian noise matrix onto the gapless mode,
\begin{equation}
Q_{\mathrm{eff}}(k)
=
\ell^T(k)
\hat Q_0(k)
\ell(k).
\end{equation}
At the saddle point, the covariance between the phase and the density--reservoir sector vanishes. Consequently, \(
\ell_0^T\hat Q_0\ell_2 = \ell_2^T\hat Q_0\ell_0 = 0\). Since the correction to the left eigenvector enters as
\(k^2\ell_2^T\), contributions involving the gapped components appear at \(\mathcal O(k^4)\). Up to \(\mathcal O(k^2)\), the projected noise is determined by the phase component of
\(\hat Q_0(k)\),
\begin{equation}
Q_{\mathrm{eff}}(k) =
\frac{\Sigma_{\psi,0}}{2\rho_0} + \frac{\kappa_0 K_m}{2\rho_0}k^2 + \mathcal O(k^4). 
\label{eq:projectedNoise}
\end{equation}
The \(k^2\) term in the noise is subleading at small \(k\) and does not affect the long-wavelength behaviour, so we drop it below. The resulting equation in real space takes the form of a stable nKSE for the effective gapless field \(\theta\)
\begin{equation}
\partial_{t}\tilde{\theta}= \nu \nabla^{2}\tilde{\theta} - \sigma \nabla^{4} \tilde{\theta} \, + \dfrac{\lambda_{\mathrm{KPZ}}}{2} {(\nabla\tilde{\theta})}^{2} + \sqrt{2 D_{\theta}}\, \xi_{\tilde{\theta}}
\label{eq:kardarparisizhangequationwithhyperviscous}
\end{equation}
where the coefficients are explicit functions of the microscopic parameters, with
\begin{equation}
\begin{gathered}
    \nu
    =
    \kappa_0 K_m,
    \qquad
    \lambda_{\mathrm{KPZ}}
    =
    -2K_m,
    \\[1.2ex]
    \sigma
    =
    \frac{
        K_m^2
        \left[
            \left(
                \Gamma_{\omega_c}^{\mathrm a}
                +
                \Gamma_{\omega_c}^{\mathrm e}
            \right)\rho_0
            +
            \Gamma_{\uparrow}
            {}+\Gamma_{\downarrow}
        \right]
    }{
        \gamma
        \left(
            \Gamma_{\omega_c}^{\mathrm a}
            +
            \Gamma_{\omega_c}^{\mathrm e}
        \right)\rho_0
    },
    \qquad
    D_{\theta}
    =
    \frac{\Sigma_{\psi,0}}{4\rho_0}.
\end{gathered}
\end{equation}
\bibliographystyle{apsrev4-2} 
\bibliography{bib_final}